\documentclass{aa}  

\usepackage{natbib}
\usepackage{graphicx}
\usepackage{txfonts}
\usepackage{hyperref}
\usepackage{lscape}
\usepackage{xcolor} 

\usepackage{multirow}

\usepackage{capt-of}

\begin{document} 
  \title{Li, C, N, and O abundances and \(^{12}\mathrm{C}/^{13}\mathrm{C}\) ratios in open clusters\thanks{Based on observations collected at the European Organisation for Astronomical Research in the Southern Hemisphere under ESO programme 085.D-0093}}
  \subtitle{Evolution and applicability as chemical clocks}
  \author{Vilius Bagdonas
          \inst{1}
          \and
          Gra\v{z}ina Tautvai\v{s}ien\.{e} 
          \inst{1}
          \and
          Rodolfo Smiljanic
          \inst{2}
          \and
          Arnas Drazdauskas
          \inst{1}
          \and
          \v{S}ar\={u}nas Mikolaitis
          \inst{1}
          }

  \institute{Vilnius University, Faculty of Physics, Institute of Theoretical Physics and Astronomy,  Saul\.{e}tekio av. 3, 10257 Vilnius, Lithuania
         \and
             Nicolaus Copernicus Astronomical Center, Polish Academy of Sciences, Bartycka 18, 00-716, Warsaw, Poland
             }

  \date{Received November 11 2026 / Accepted 15 December 2026}

  \abstract
    {} 
{We aim to investigate the evolution of Li, C, and N abundances and carbon isotope ratios in giants of open clusters and to examine how the first dredge-up, the onset of extra mixing on the red giant branch, and the evolution to the red clump affect elemental abundances. We also tested the applicability of \(A(\mathrm{Li})\) and [C/N] as age indicators in evolved stars.  
}{
    We performed high-resolution spectroscopic observations and differential analysis of 50 giant stars in ten open clusters with ages from 127~Myr to 2~Gyr and determined the main stellar atmospheric parameters, as well as abundances of Li, C, N, O, and \(^{12}\mathrm{C}/^{13}\mathrm{C}\) ratios. 
    The lithium abundances were corrected for deviations from the local thermodynamic equilibrium. The stars were separated into groups according to their evolutionary phase and compared with stellar evolution models. To investigate the Li–age relation over a wider age range, we combined our measurements with data from the literature, compiling a sample of 58 open clusters.
}{
    The comparison with stellar evolution models shows that theoretical predictions and observational data of C, N, and \(^{12}\mathrm{C}/^{13}\mathrm{C}\) agree quite well; however, the Li abundance distributions are not understood well enough. The data provided in this work follow the [C/N]--log(Age) relations found for open clusters in the $Gaia$-ESO survey well. Lithium abundances as age indicators for giants were investigated for the first time. The Li abundances in giants are less sensitive to the age compared to those of dwarfs; only for giants in the upper part of the red giant branch does the relation become steeper. Our study shows that Li abundances in some low-mass red clump stars are higher than those in giants above the red giant branch luminosity bump, indicating a possible Li production during the helium flash.  
}{}


\maketitle

\section{Introduction} \label{sec:introduction}

Age, being one of the most important parameters in astronomy, has always faced challenges in its derivation \citep[see the review by][]{Soderblom10}. Isochrone-based methods exhibit rather large uncertainties, while, for example, asteroseismic methods of age determination are applicable only for stars with detected solar-like pulsations. There are, of course, several other ways to estimate stellar age, such as using gyrochronology or activity--age relations; however, all of the mentioned methods have limitations, as mostly they work best for specific types of stars.

In recent years, the chemical clock method, which uses chemical element abundances to evaluate the age of stars, is gaining momentum \citep[e.g.,][and references therein]{Roberts26, Tautvaisiene25, Casali25, Pakstiene26, Mikolaitis26}. This method has now been applied to various elements or element ratios, and is attempting to determine which constraints --  metallicity, Galactocentric distance, or other factors -- are necessary to more precisely define the relationship between age and stellar chemical composition. 

The most studied chemical clocks are ratios between elements of $s$- and $\alpha$-process origins, for example, [Y/Mg] \citep{daSilva2012, Nissen17, Casali20, Vazquez22, Mikolaitis26} -- this is because both of these processes occur at different timescales of evolution of the Galaxy \citep{Molero2025}. In this way, the abundance ratios of these elements are very  informative. However, lighter chemical elements, namely, Li, C, and N, are also promising age indicators (e.g., \citealt{Jeffries23, Tautvaisiene25}). The abundances of these elements change in stellar atmospheres during their evolution, making these elements age indicators as well. 

In the context of chemical clocks, carbon and nitrogen abundance ratios in stars after the first dredge-up (1DUP)  were discovered to be useful tools by several recent studies \citep{Salaris15, Martig16, Lagarde17, Casali19, Spoo22, Spoo25, Roberts26, Lu26, Pakstiene26}. In a recent $Gaia$-ESO Survey publication (\citealt{Tautvaisiene25}), it was demonstrated that when using [C/N] ratios as potential indicators of stellar age, the evolutionary stage of stars must be taken into account. This is because multiple stellar events occur that change the abundances of carbon and nitrogen in the stellar atmospheres. 

Firstly, there is 1DUP \citep{Iben65}, when the abundances of $^{13}$C and $^{14}$N increase on the surface of low-mass stars, while $^{12}$C decreases. This results in a reduction of the $^{12}\text{C}/^{13}\text{C}$ and C/N ratios. These ratios are further reduced because of the extra mixing processes occurring at the luminosity bump, but only in stars with masses below $\sim$2.2\,$M_\odot$. The main proposed reasons for this mixing are thermohaline-induced mixing and rotation-induced mixing \citep[][and references therein]{Lagarde19}. This extra mixing takes place until the tip of the red giant branch (RGB). Finally, there is the helium flash, which may further modify the composition of stellar photospheres by increasing the abundance of $^{14}$N (e.g., \citealt{Tautvaisiene25}).

The lithium abundance, as is the case with carbon and nitrogen, changes during the stellar mixing processes and does not reflect the Galactic chemical evolution directly. In general, lithium undergoes a complex cosmic and stellar chemical evolution. First, lithium was produced by Big Bang nucleosynthesis and later the interstellar medium was enriched with additional lithium by cosmic-ray spallation, asymptotic giant branch stars, novae, and other stellar sources \citep{Reeves70, Romano01, Prantzos12}. During the stellar pre-main-sequence phase, due to convection, lithium is transported to deeper layers which exceed temperatures at which lithium is destroyed -- 2.5~MK \citep{Bodenheimer65, Dantona84, Jeffries14}. In the main sequence, lithium is also further destroyed, when transferred to the interior regions, where the temperature exceeds 2.5~MK. However, this lithium depletion depends on stellar mass, internal structure, and rotation \citep{Dumont21, Charbonnel26}, as, for example, low-mass stars have deeper convective envelopes than hotter, more massive stars. As stars evolve to the RGB, the 1DUP mixes lithium-poor interior material into the surface, further reducing surface lithium abundances \citep{Charbonnel26}. Finally, lithium is again reduced at the RGB luminosity bump, after which A(Li) can drop below 0~dex \citep[and references therein]{Charbonnel26}. 

Recently, it was suggested that additional Li enrichment may occur during the transition from the RGB tip to the red clump (RC) \citep[e.g.,][]{Kumar20, Magrini21c}. \citet{Schwab20} proposed that internal gravity waves generated during the He-core flash can induce rapid mixing and transport $^{7}$Be to cooler layers, where it decays into $^{7}$Li. \citet{Mori21} suggest that additional stellar energy losses could delay the He flash, increase the He-core mass, and enhance the thermohaline mixing and $^{7}$Be production. \citet{Denissenkov24} propose that Li enrichment may already begin near the RGB tip through increasingly efficient extra mixing driven by magnetorotational instability or magnetically enhanced thermohaline convection. \citet{Li25} suggest that rotation-driven meridional circulation can transport $^{7}$Be from the H-burning region to the convective envelope and produce Li-rich RC stars. \citet{Mallick25} suggest that the observed association between enhanced Li and strong He~I absorption in RC stars may be linked to the He-core flash and subsequent sub-flashes. \citet{Wu25} find that internal-gravity-wave-induced mixing is a promising mechanism for transporting $^{7}$Be outward during the He-flash/RC phase, with rotation potentially enhancing the effect. \citet{Singh25} propose that a previous binary interaction or stellar merger events may provide an additional pathway or prerequisite for producing Li-rich RC stars.

Despite the complexity of lithium evolution in stellar objects, younger stars tend to retain higher lithium abundances than older stars, making lithium a valuable, although complex, age diagnostic. Currently, lithium is most studied as an age indicator for pre-main-sequence stars, young solar-type stars, and young open clusters \citep{Soderblom10, Jeffries14, Jeffries23}.
However, there is a lack of studies in which lithium is directly used to study ages in giant stars.

In this paper, we present a comprehensive spectroscopic analysis of 50 giant stars belonging to ten open clusters. We determined the main atmospheric parameters, the abundances of oxygen, carbon, nitrogen, and lithium, as well as the ratios of $^{12}\text{C}/^{13}\text{C}$. Additionally, we determined lithium abundances for stars observed with the same telescope and spectrograph and investigated in \citet{Drazdauskas16} and \citet{Bagdonas18}. Furthermore, we investigated abundance-age relations by adding clusters from other works. This work aims to explore the applicability of lithium and C and N abundances as chemical clocks.

\section{Observations and method of analysis}

\subsection{Observations}

The high-resolution echelle spectrograph FEROS \citep[Fiber-fed Extended Range Optical Spectrograph,][]{Kaufer99} on the 2.2~m Max Planck Gesellschaft/European Southern Observatory (MPG/ESO) Telescope in La Silla was used to obtain spectra for our sample stars. The spectra cover the wavelength range of 3600--9200~\AA\, over 39 orders with a spectral resolution of 48\,000. Data reduction was performed with the FEROS Data Reduction System pipeline within MIDAS. 

Exposure times were selected according to the magnitudes of the objects and varied from 60 to 3600~s. The spectra had signal-to-noise ratios (S/N) between 64 and 183 per pixel, with a median value of 120. The main information on  the observed objects is present in Table~\ref{list_of_stars}. References for the stellar numbering are presented in the notes of the aforementioned table. The table also presents the $Gaia$\,DR3 photometric indices $G$ and $G_{\mathrm{BP}-\mathrm{RP}}$ \citep{Gaia16, Gaiadr3} that were used to construct the colour-magnitude diagrams (Fig.~\ref{CMD-clusters}).

During the same observational run, spectra of stars in three open clusters (IC\,4756, NGC\,4609, and NGC\,5316) already investigated by \citet{Drazdauskas16} and \citet{Bagdonas18} were also observed; however, lithium abundances were not determined. In this work, we used these archival spectra to determine lithium abundances and used the previous determinations of atmospheric parameters, C, N, and O abundances, and carbon isotope ratios.

\subsection{Sample selection}

The stars for this study were selected from \citet{Mermilliod08}, which presents member stars of open clusters according to their radial velocities (RV),  variability, and duplicity. Two stars in our sample were identified as single-lined spectroscopic binaries (SB1) and had their orbits determined 
(IC\,4725\,150 and NGC\,6709\,303); however, this does not prevent them from being studied in our work. After observations, for each spectrum, a cross-correlation function (CCF) was computed, showing that no double-line binaries were present in our sample.

In addition to memberships derived from RVs by \citet{Mermilliod08}, there are other studies on memberships based on radial velocities, proper motions, photometry, and spatial positions of stars. Thus, for our programme stars, we carefully searched the literature for works on our cluster stars for their membership information \citep{Vasilevskis57, Thackeray62, Landolt64b, Eggen69, Mcclure72, Sanders72, Feinstein74, Hawarden74, Bolton76, Claria83, Claria85, Claria89, Eggen83, Hakkila83, Geisler88, Anthony-Twarog89b, Mermilliod90, Geisler92, Kozhurina-Platais95, Nordstroem96, Nordstroem97, Sears97, Baumgardt00, Dias01, Dias02b, Dias14, Mermilliod01, Meibom02, frinchaboy08, Kharchenko04, Kharchenko13, Smiljanic09, Sampedro17, Cantat-Gaudin18b, Cantat-Gaudin18a, Jadhav21, Jaehnig21, Jackson22, vanGroeningen23, Gutierrez-Albarran24, Hunt24}. 
We have also collected the distances of stars from studies by \citet{Bailer-Jones18}, \citet{Anders19}, \citet{Bailer-Jones21}, \citet{Anders22} and compared those with cluster distances. Thus, we believe that all stars in our sample are members of their clusters.

\subsection{Atmospheric parameters and elemental abundances} \label{atmparams}

Stellar atmospheric parameters (effective temperature, $T_\text{eff}$; surface gravity, $\text{log}\,g$; metallicity, [Fe/H]; microturbulence velocity, $v_\text{t}$) were determined using a standard spectroscopic method using neutral and ionised iron lines. The equivalent widths of the iron lines were measured with the DAOSPEC programme package \citep{Stetson08}. From equivalent widths, atmospheric parameters were derived using the MOOG programme package \citep{Sneden73}, by reaching minimal slopes in [Fe/H] vs. excitation potential and [Fe/H] vs. equivalent width planes, and by matching abundances of neutral and ionised iron lines. Stellar atmospheric parameters are presented in Table~\ref{atmosph_param}.

We used a grid of MARCS stellar atmosphere models \citep{Gustafsson08} and \citet{Grevesse07} solar abundances. The analyses were differential to the Sun spectrum from \citet{Kurucz05}. 

Spectral synthesis was performed with the TURBOSPECTRUM code \citep{Alvarez98, Plez12} with the $Gaia$-ESO atomic and molecular line lists \citep{Heiter15, Heiter2021}. Spectral synthesis was used to derive abundances of lithium, carbon, nitrogen, and oxygen. The lithium abundances were determined from the 6708\,\AA\ line. For lithium, we applied non-local thermodynamic equilibrium (NLTE) corrections from the INSPECT database \citep{Lind09}. Carbon abundances were derived using the  C$_{2}$ Swan (1,0) and (0,1) band-heads at 5135\,\AA\ and 5635\,\AA\, respectively. For nitrogen abundance determination, two $^{12}$C$^{14}$N line regions at 6470--6485\,\AA\, and 7980--8005\,\AA\ were used. The oxygen abundances were determined from the forbidden [O\,{\sc i}] line at 6300\,\AA. The $^{12}\text{C}/^{13}\text{C}$ ratio was determined from the $^{13}\text{C}^{14}\text{N}$ feature at 8004.7\,\AA.

\subsection{Other properties of targeted clusters}

After determining the atmospheric parameters for our stars, we compared them with the PARSEC evolutionary tracks \citep{Bressan12}. For the construction of evolutionary tracks, we used the mean metallicity of a cluster determined in this work and the age from \citet{Dias21}. 
Using the evolutionary tracks, we determined the turn-off masses of the clusters. 

We also calculated the mean Galactocentric distances $R_{\mathrm{mean}}$. To determine $R_{\mathrm{mean}}$ we used a Python-based \textit{galpy} package  \citep{Bovy15}. The input Solar parameters were $R_{\odot}=8$~kpc and $V_{\mathrm{circ}}=220$~km~s$^{-1}$ (both \citet{Bovy12}), $z_{\odot}=0.02$~kpc \citep{Joshi07}, and LSR of $U,~ V,~ W = 11.1, 12.24, 7.25~ \mathrm{km~s}^{-1}$ \citep{Schonrich10}. Stellar input parameters (RA, DEC, distance, pmRA, pmDEC, RV) were collected from \citet{Hunt24}. The ages, heliocentric distances, $R_{\mathrm{mean}}$, and turn-off masses $M_{\text{TO}}$ are presented in Table~\ref{tab:rgc-ages}.

\begin{table}
\centering

\caption{Properties of the programme clusters.}
\label{tab:rgc-ages}
    \begin{tabular}{lccccccc}
    \hline
    \hline
    \noalign{\smallskip}
Cluster & Age & log(Age[yr]) & $d_\odot$ & $R_{\mathrm{mean}}$ & $M_{\text{TO}}$ \\
 & Gyr & & pc & kpc & \(M_\odot\) \\
             \hline
   \noalign{\smallskip}
                   \noalign{\smallskip}
IC\,4651			&	2.065	&	9.315		&	 911 &	7.13  & 1.45	\\
IC\,4725			&	0.167	&	 8.223	    &	 645 &	7.13  & 3.57	\\
NGC\,3680			&	1.959	&	9.292	    &	1023		 &	7.76  & 1.45\\
NGC\,3960		    &	0.955	&	 8.980	    &	 2208   &	7.83  & 1.82	\\
NGC\,5822	        &	 1.094	&	 9.039	    &	 808 &	7.51  & 1.76	\\
NGC\,6067			&	0.127	&	 8.105    	&	 1957 &	6.55  & 3.94	\\
NGC\,6259			&	0.329	&	8.517		&	 2159 &	 5.78 & 2.74	\\
NGC\,6281			&	0.328	&	8.516	&	521		 &	7.55  & 2.75\\
NGC\,6709		&	0.161	&	 8.206	&	 1048   &	7.10  & 3.60	\\
NGC\,6940	&	 1.175		&	 9.070	&	 1011 &	8.06  & 1.74	\\
    \hline
\end{tabular}

\tablefoot{Ages were taken from \citet{Dias21}, heliocentric $d_\odot$ distances -- from \citet{Hunt24}. Mean Galactocentric distances $R_{\mathrm{mean}}$ and  turn-off masses $M_{\text{TO}}$ were determined in the present study.}

\end{table}

\subsection{Comparison with other studies}

We compared the NLTE $A$(Li) values with several recent studies. 
For 13 matching stars with \citet{DelgadoMena16} for IC\,4651, NGC\,3680, NGC\,5822, the difference in Li abundances is $0.01\pm0.26$. For 25 matching stars with \citet{Tsantaki23} for IC\,4651, NGC\,3680, NGC\,3960, NGC\,5822, and NGC\,6281, the difference is $0.32\pm0.23$. For 11 matching stars in NGC\,5822, NGC\,6067, NGC\,6259, NGC\,6281, and NGC\,6709 with the $Gaia$-ESO Survey \citep{Hourihane23}, the difference is $-0.03\pm 0.17$ (before comparing, we applied the NLTE corrections to the Li abundances in that study the same way as in our work). And for ten matching stars in NGC\,5822 with \citet{Holanda26}, the difference is $0.08\pm 0.14$. The agreement is not as good with \citet{Tsantaki23} as it is with the other studies.

The CNO abundances were recently studied in some clusters of our sample by \citet{BocekTopcu19}, in the $Gaia$-ESO Spectroscopic Survey by \citet{Tautvaisiene25}, and by \citet{Holanda26}. Other determinations of carbon isotope ratios were done for 10 stars of our sample by \citet{Tautvaisiene25} and \citet{Holanda26}. In Table~\ref{element-differences} we present average C, N, and O abundance differences and differences in $^{12}\mathrm{C}/^{13}\mathrm{C}$ determinations between our study and the literature for matching stars. 
 Our abundances and atmospheric parameters agree well with the results in these studies within the uncertainties.

\begin{table*}
	\centering
    \caption{Average abundance differences between our and other studies.}
    \label{element-differences}
    \setlength{\tabcolsep}{3pt}
    \begin{tabular}{lccccc}
    \hline
    \hline
    \noalign{\smallskip}

Study & Matching OC		&	$\left\langle \Delta [\mathrm{C}/\mathrm{Fe}] \right\rangle$	&	$\left\langle \Delta [\mathrm{N}/\mathrm{Fe}] \right\rangle$	&  $\left\langle \Delta [\mathrm{O}/\mathrm{Fe}] \right\rangle$& $\left\langle \Delta\, ^{12}\mathrm{C}/^{13}\mathrm{C} \right\rangle$\\
	\hline
	\noalign{\smallskip}
    \noalign{\smallskip}
\citet{BocekTopcu19}&	NGC\,6940	&	$-0.01\pm{0.04}$~(10)  &$-0.13\pm{0.05}$~(10) &	$0.14\pm{0.07}$~(10) & $0\pm{3}$~(7)\\
\citet{Tautvaisiene25} &NGC\,6067/6259/6281/6709	&	$0.1\pm{0.06}$~(11)  & $0.06\pm{0.07}$~(11) &	$0.13\pm{0.09}$~(11)&			\\
\citet{Holanda26}&	NGC\,5822	&	$-0.12\pm{0.04}$~(11)  & $0.05\pm{0.1}$~(11) &	$0.09\pm{0.05}$~(11) &	$3\pm{5}$~(3)\\
    \hline
    \end{tabular}
    \tablefoot{ Values in parentheses show the number of stars used to calculate abundance average. \citet{BocekTopcu19} values used here are determined in the optical region.}
\end{table*}

\subsection{Estimation of uncertainties}

\begin{table}
\centering
\caption{Effects on the derived abundances and isotope ratios, resulting from abundance changes of C, N, and O for the stars NGC\,6259\,3001 and NGC\,6940\,139.}
\label{tab:cno-unc}
    \begin{tabular}{lcccccc}
    \hline
    \hline
    \noalign{\smallskip}
Species & $\Delta$ C & $\Delta$ N & $\Delta$ O \\
 & $\pm0.1$~dex & $\pm0.1$~dex &$\pm0.1$~dex \\
             \hline
   \noalign{\smallskip}
   \multicolumn{4}{c}{NGC~6259\,3001}\\
                   \noalign{\smallskip}
$\Delta$ C			&	--		&	 $\pm0.00$	&	 $\pm0.04$	\\
$\Delta$ N			&	$\mp0.17$	&	--		&	 $\pm0.12$	\\
$\Delta$ O			&	$\pm0.02$	&	$\mp0.01$	&	--		\\
$\Delta$ C/N		&	$\pm0.93$	&	 $\mp0.22$	&	 $\mp0.18$	\\
$\Delta ^{12}{\rm C}/^{13}{\rm C}$	&	 $\pm17$		&	 $\pm9$	&	 $\mp8$	\\
    \hline
   \noalign{\smallskip}
   \multicolumn{4}{c}{NGC~6940\,139}\\
                   \noalign{\smallskip}
$\Delta$ C			&	--		&	 $\pm0.00$	&	 $\pm0.03$	\\
$\Delta$ N			&	$\mp0.12$	&	--		&	 $\pm0.06$	\\
$\Delta$ O			&	$\pm0.01$	&	$\pm0.00$	&	--		\\
$\Delta$ C/N		&	$\pm0.69$	&	 $\mp0.22$	&	 $\mp0.07$	\\
$\Delta ^{12}{\rm C}/^{13}{\rm C}$	&	 $\pm4$		&	 $\pm4$	&	 $\mp2$	&	\\
    \hline
\end{tabular}
\end{table}

Two types of uncertainty must be considered: random and systematic. Random uncertainties affect each spectral line independently and differently from the rest. Usually, these uncertainties arise from continuum placement, line fitting procedures, and uncertainties in the atomic parameters of each line. Fortunately, uncertainties from atomic parameters are greatly reduced when the differential technique is used.

Random uncertainties can be approximately calculated from the scatter of the derived abundances from individual lines for each element in each star. In cases when the element had only one line, the random uncertainties were determined by changing the continuum value by its estimated noise value of each star and determining by how much the abundance varies. Uncertainties for all elements of all stars are presented in Table~\ref{element-abund}, together with the elemental abundances. The average random uncertainty for all elements can be roughly approximated by averaging all scatter values of all elements in all stars, which in this work is equal to about 0.05~dex.

Uncertainties of carbon, nitrogen, and oxygen abundances depend on each other. Carbon and oxygen are bound by molecular equilibrium and their abundances are measured together as changes or uncertainties in the abundance of one element affect the other, as well as the abundance of nitrogen and $^{12}{\rm C}/^{13}{\rm C}$. These relations are presented in Table~\ref{tab:cno-unc}.

Systematic uncertainties, which have an effect on all lines together, come from uncertainties in atmospheric parameters. The mean uncertainties of atmospheric parameters of all stars in this work are: $\sigma_{{T{\text{eff}}}} = 54$~K, $\sigma_{{{\text{log}}g}} = 0.18$~dex, $\sigma_{\text{[Fe/H]}} = 0.09$~dex, $\sigma_{v_{\text{t}}} = 0.20$~km s$^{-1}$. To determine abundance changes caused by these uncertainties, for stars NGC\,6259~3001 and NGC\,6940~139 in our sample, we changed each atmospheric parameter by the aforementioned values and kept the other parameters fixed. The resulting abundance changes are presented in Table~\ref{uncertainties_parameters}.

Uncertainties of $R_{\mathrm{mean}}$ were estimated by running the \textit{galpy} package 100 times and changing the input parameters by their uncertainty values assuming a normal distribution. After receiving 100 results of $R_{\mathrm{mean}}$ for each cluster, results that deviate  more than $3\sigma$ from the average were discarded.

\begin{table}
	\centering
    \caption{Effects on derived abundances, $\Delta$[A/H], resulting from model changes by mean uncertainties of atmospheric parameters for stars NGC\,6259\,3001 and NGC\,6940\,139.}
    \label{uncertainties_parameters}
    \begin{tabular}{lccccc}
    \hline
    \noalign{\smallskip}
Species & ${ \Delta T_{\rm eff} }\atop{ \pm{54}{\rm~K} }$ & ${ \Delta \log g }\atop{ \pm{0.18} }$  & ${ \Delta {\rm [Fe/H]} }\atop{ \pm{0.09}}$ &${ \Delta v_{\rm t} }\atop{ \pm{0.20}~{\rm km~s}^{-1}}$ & Total \\
    \noalign{\smallskip}
    \hline
    \noalign{\smallskip}
\multicolumn{6}{c}{NGC~6259\,3001}\\
\noalign{\smallskip}
Li & $\pm{0.09}$& $\pm{0.03}$ & $\pm{0.02}$& $\pm{0.00}$& 0.10\\
C (C$_{2}$) &	$\mp{0.01}$	& 	$\pm{0.02}$	& 	$\pm{0.02}$	&	$\pm{0.02}$	&	0.04    \\
N (CN)      &	$\mp{0.03}$	 	& $\pm{0.09}$	& 	$\pm{0.02}$	&	$\mp{0.04}$	&	 0.10  \\
O ({[O\,{\sc i}]}) &	$\pm{0.01}$		& 	$\pm{0.07}$	&	$\pm{0.01}$ 	&	$\mp{0.01}$	&	0.07   \\
$^{12}{\rm C}/^{13}{\rm C}$ & 	$\pm{3}$	& 	 $\mp{5}$	& 	$\mp{6}$	&	$\mp{1}$	&	 8  	\\

    \hline
    \noalign{\smallskip}
\multicolumn{6}{c}{NGC~6940\,139}\\
\noalign{\smallskip}
Li & $\pm{0.08}$& $\pm{0.00}$& $\pm{0.02}$& $\pm{0.00}$& 0.08\\
C (C$_{2}$) &	$\pm{0.01}$	& 	$\pm{0.02}$	& 	$\pm{0.03}$	&	$\pm{0.00}$	&	0.04    \\
N (CN)      &	$\pm{0.05}$	 	& $\pm{0.03}$	& 	$\pm{0.04}$	&	$\mp{0.01}$	&	 0.07  \\
O ({[O\,{\sc i}]}) &	$\pm{0.01}$		& 	$\pm{0.09}$	&	$\pm{0.01}$ 	&	$\pm{0.00}$	&	0.09   \\
$^{12}{\rm C}/^{13}{\rm C}$ & 	$\mp{1}$	& 	 $\mp{1}$	& 	$\mp{3}$	&	$\pm{0}$	&	 3  	\\

    \noalign{\smallskip}
    \hline
    \end{tabular}
\end{table}

\section{Results and discussion}

In this study, we provide homogeneous results of atmospheric parameters and abundances of Li, C, N, and O for 10 open clusters (Tables~\ref{atmosph_param} and \ref{element-abund}, respectively). We also determined lithium abundances for the clusters IC\,4756 \citep{Bagdonas18} and NGC\,5316 \citep{Drazdauskas16} and present these results in Table~\ref{li-previous-studies}.

As all stars in our sample have evolved beyond the 1DUP, in this work, we followed the study by \citet{Tautvaisiene25}, and divided our cluster stars into three groups: those which are below the RGB luminosity bump (BB), above the luminosity bump (AB), and in the red clump (RC). Stars of higher masses, which do not have the RGB luminosity bump on their RGB, are marked as RGB stars. To determine the evolutionary phases of our cluster stars, we used the PARSEC evolutionary tracks \citep{Bressan12} as well as took into account values of the $^{12}\text{C}/^{13}\text{C}$ and C/N ratios as they are lower in RC stars compared to less evolved RGB stars. 

\subsection{Barium star NGC\,5822\,201}

In our sample of stars, we have one barium star -- NGC\,5822\,201, identified by \citet{KatimeSantrich13}. We remind the reader that barium stars, first identified in a work by \citet{Bidelman51}, are K and G spectral type stars, with high abundances of barium and other heavy chemical elements as well as abnormally strong bands of CH, C$_{2}$, and CN. These stars obtain their unusual elemental enrichment, not from their own internal processes but through stellar winds from a binary companion, which enriched itself in $s$-process elements during the asymptotic giant branch (AGB) phase.

The atmospheric parameters determined for this star in our work are similar to those determined in \citet{Smiljanic09}, \citet{KatimeSantrich13}, and \citet{Holanda26}. The determined abundance of lithium, $A$(Li)$_{\mathrm{NLTE}}$~=~$1.07\pm{0.15}$, is similar to the Li abundances  determined by \citet{DelgadoMena16}, \citet{Tsantaki23}, and \citet{Holanda26}. In our work, the RC stars in the cluster have an average [N/Fe] of $0.28\pm{0.02}$~dex and [O/Fe] of $0.02\pm{0.07}$~dex, compared to the barium star with $0.33\pm{0.05}$~dex and $0.08\pm{0.05}$~dex, respectively. A similar oxygen abundance, [O/Fe]~=~0.10, for this barium star was determined by \citet{KatimeSantrich13} and [O/Fe]~=~0.07 by \citet{Holanda26}.  As expected, our study shows an enhanced carbon abundance, [C/Fe]~=~$0.12\pm{0.03}$, in this star compared to the [C/Fe] average of the RC cluster stars of $-0.29\pm{0.01}$~dex. 
\citet{KatimeSantrich13} and \citet{Holanda26} determined a similarly enhanced carbon abundance  ([C/Fe]~=~0.11 and [C/Fe]~=~0.21, respectively), while the study by \citet{Smiljanic09} did not find carbon overabundance ([C/Fe]~=~$-0.19$) compared to other cluster stars. The enhanced carbon value and similar nitrogen value compared to normal giants derived in our study agree with the results by \citet{Roriz25}. They investigated the abundances of CNO in 180 Ba giants and also found that the C abundances in Ba stars are systematically larger than those of normal giants, while the N abundances are similar to those of normal giants. 

 The C/N ratios in the previous analyses of this barium star provided quite different values. The C/N ratio equal to 0.89 was determined by \citet{Smiljanic09}, a higher C/N ratio of 1.51 was determined by \citet{KatimeSantrich13}; and finally, the closest C/N result of 2.95 to ours was determined by \citet{Holanda26}. 
In our work, the C/N ratio in NGC\,5822\,201 is equal to $2.49\pm 0.33$.

 For the carbon isotope ratio, only the lowest value of 27 could be accepted for NGC\,5822\,201 in our work due to a fairly noisy spectrum at the $^{13}{\rm C}^{14}{\rm N}$ line. The $^{12}\text{C}/^{13}\text{C}$ ratios for this star were provided by \citet{Smiljanic09}, 13, and by \citet{Holanda26}, 24. This last value is rather close to ours.

\subsection{Lithium}
\label{Li-evol}

\begin{figure*}
   \centering
   \includegraphics[width=1.0\textwidth]{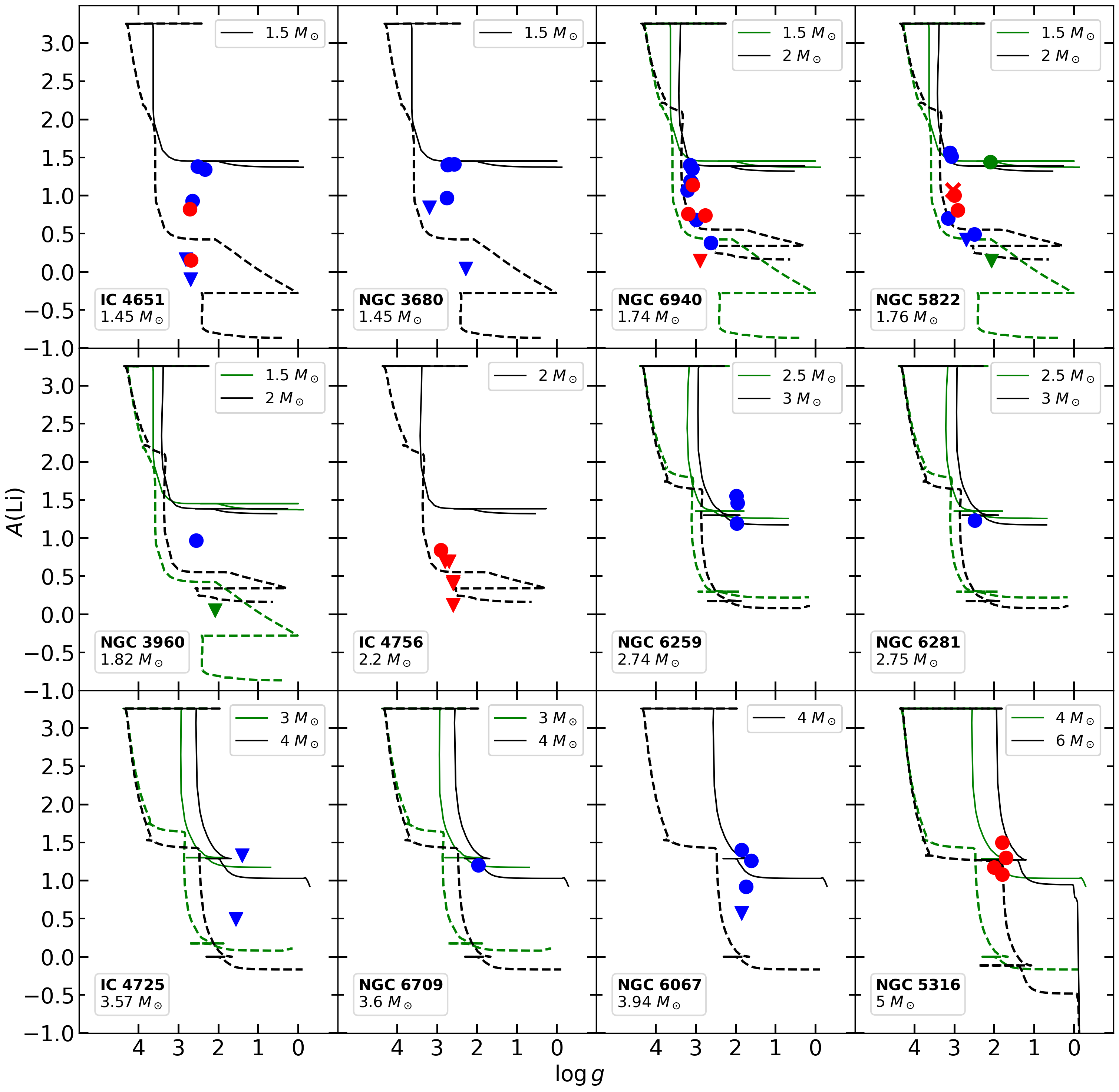}
   \caption{Lithium abundances of investigated cluster stars as a function of log\,$g$. The red circles mark the red clump stars, blue -- RGB stars which are below the RGB luminosity bump or have not experienced extra mixing due to larger masses, green -- RGB stars above the RGB luminosity bump. The triangles mark stars with an upper limit of the lithium abundance value. The cross symbol depicts the barium star. The solid lines represent the 1DUP model predictions, and the dashed lines -- thermohaline- and rotation-induced extra mixing model predictions (\citet{Lagarde12}). }
              \label{Lithium-models}
\end{figure*}

Figure \ref{Lithium-models} shows NLTE lithium abundances vs. log\,$g$ relations for stars in this study arranged by the cluster turn-off masses. For comparison, we show  models from \citet{Lagarde12} for 1DUP (solid lines) and thermohaline- and rotation-induced extra mixing (dashed lines). We used models calculated for the Solar metallicity ($Z$\,=\,0.014).

The graphs show that all our cluster stars have already undergone the 1DUP, during which the surface lithium abundance is substantially reduced because the convective envelope reaches deeper Li-depleted layers \citep{Iben67, Charbonnel00, Charbonnel10} and their lithium abundances $A$(Li) are already at 1.5~dex or lower. 

The RGB BB stars (blue symbols) in the old open clusters (OCs) with turn-off masses lower than $\sim 2\,M_\odot$ show the Li abundances predicted by the 1DUP or lower. The lower Li abundances do not necessarily imply that the extra mixing induced by thermohaline has altered them. Models including rotation-induced mixing predict additional Li depletion already during the main-sequence and early post-main-sequence phases, resulting in lower post-1DUP Li abundances than predicted by standard models \citep{Charbonnel10, Smiljanic2010, Lagarde12}. Indeed, \citet{Magrini21b} found that models including rotation-induced mixing provide a better description of the Li abundances of subgiant and RGB stars, with rotation being the dominant nonstandard mixing process before the luminosity bump. Consequently, the BB stars lying below the standard 1DUP predictions in Fig.~\ref{Lithium-models} may reflect different rotational histories and/or different initial Li abundances rather than extra mixing that is associated with the RGB luminosity bump.
In clusters with larger turn-off masses, Li abundances in the RGB stars predominantly reflect the 1DUP predictions; however, the number of the investigated stars is not large enough to reach a firm conclusion.  

The stars located above the RGB luminosity bump in our sample are shown by the green symbols.
The RGB AB stars NGC\,5822\,1 and NGC\,3960\,102 agree with the thermohaline- and rotation-induced extra mixing model even though they only have upper limit lithium abundances. These stars experienced extra mixing, and their $A$(Li) abundances, as expected, lie somewhere between 0.0--0.5\,dex. 
However, another AB star in the cluster NGC\,5822 (240) shows the $A$(Li) abundance corresponding to the prediction of the 1DUP model and does not indicate additional extra mixing that should have occurred during and after the luminosity bump when the molecular-weight discontinuity produced by the first dredge-up is erased by the advancing H-burning shell \citep{Charbonnel07, Charbonnel10}. 

\begin{figure}
   \centering
   \includegraphics[width=0.5\textwidth]{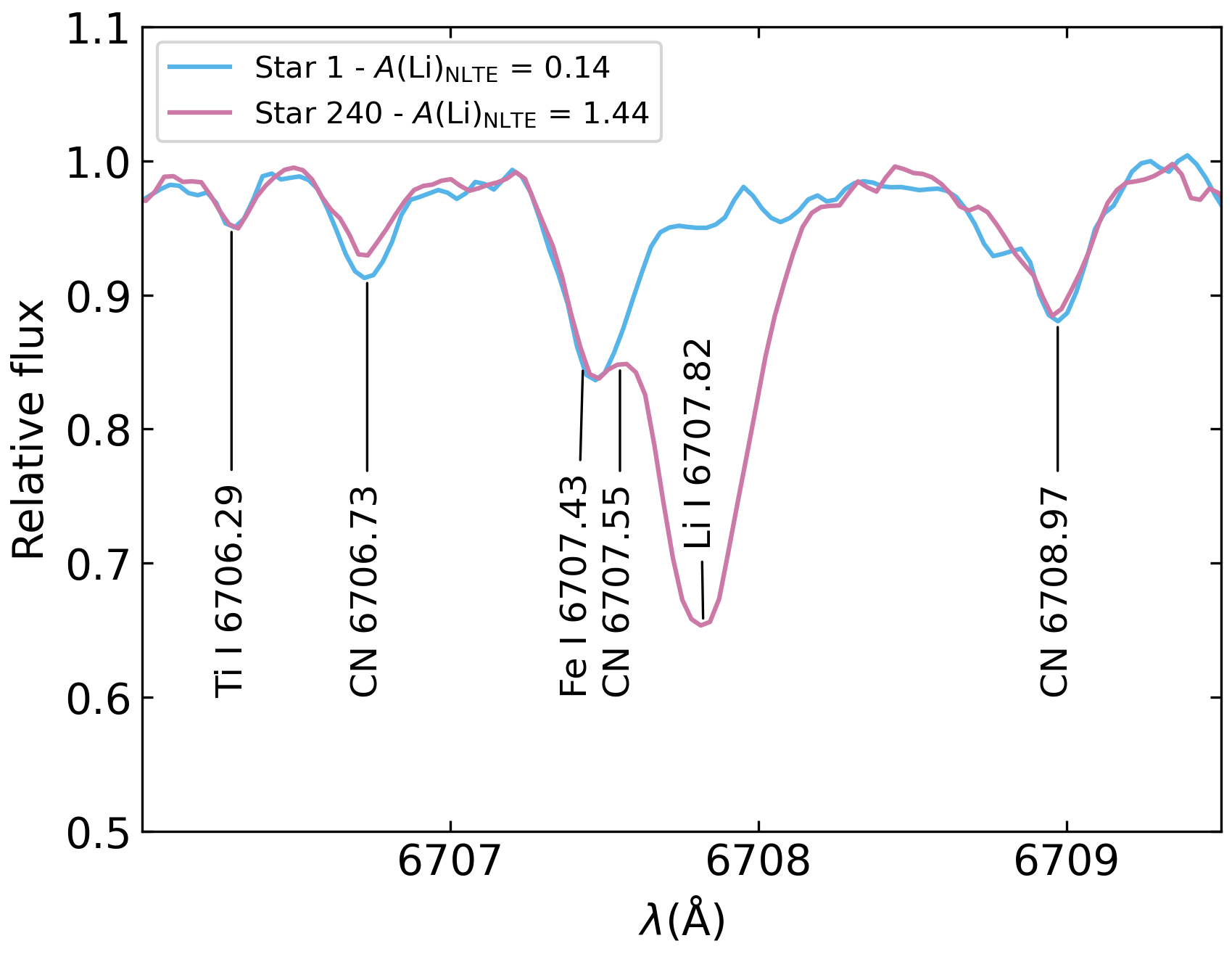}
   \caption{Comparison of the lithium line 6707.8\,\AA\ in two AB stars of the open cluster NGC\,5822 (1 and 240).}
              \label{lithium-ngc5822}%
\end{figure}

Figure \ref{lithium-ngc5822} shows the Li line 6707.8\,\AA\ in the stars NGC\,5822\,1 and NGC\,5822\,240. Although both of these stars are at the above RGB luminosity bump phase and have almost identical atmospheric parameters, star 1 shows a low upper-limit lithium abundance value as predicted, while star 240 has a pronounced lithium detection. Interestingly, a similar situation has previously been observed in giants of the open cluster Trumpler\,20, which has about the same turn-off mass as NGC\,5822. The reasons for the Li abundance differences in these stars are unclear \citep[see the Trumpler\,20 discussion in][]{Smiljanic2016tr20}. 

The red clump stars (red symbols in Fig.~\ref{Lithium-models}) show quite a large spread of Li abundances in low turn-of mass OCs. In IC\,4651, NGC\,6940, and NGC\,5822, there are RC stars with Li abundances not as low as predicted by the thermohaline- and rotation-induced extra mixing model predictions (\citep{Lagarde12}. Standard models do not predict that stars during the helium-flash or at the red clump stage modify the Li abundance. However, recent observational studies suggested that in low mass red clump stars a mechanism, on which no broad consensus has yet been reached, enriches low mass stars with lithium \citep[e.g.][]{Kumar20, Magrini21c}. 

The RC stars in IC\,4756 (2.2\,$M_\odot$) already have quite similar Li abundances that agree with the model including the extra mixing, as expected. And finally, the RC stars investigated in NGC\,5316 (5\,$M_\odot$), have Li abundances that do not show evidence of rotation-induced mixing, which may be present in stars of high masses. Their Li abundances agree with the 1DUP model.

In the RC barium star, the determined lithium abundance $A$(Li)$_{\mathrm{NLTE}}$~=~$1.07\pm{0.15}$ (red cross) lies between the model predictions for 1DUP  and thermohaline- and rotation-induced extra mixing in NGC\,5822 with a turn-of-mass of 1.76\,$M_\odot$.
 In general, there are not many studies that investigated lithium in barium stars. \citet{Pinsonneault84} analysed lithium in 26 classical and mild barium stars and found that classical barium stars followed a lithium--stellar mass relation similar to that of ordinary K giants, whereas mild barium stars generally showed considerably lower lithium abundances, in many cases with only upper limits. \citet{Lambert93} showed that the absorption feature near the Li\,I 6707.8\,\AA\ line in classical barium giants is significantly affected by an unidentified blend, whose strength correlates with a Ce\,II line, and consequently derived mainly upper limits for their lithium abundances. The lithium abundance of the barium star in NGC\,5822 lies slightly above the Li abundances of other RC stars in this cluster, or could be slightly lower if blended with some unidentified line.

\subsection{Lithium as a chemical clock}
\label{sec:lithium-clock}

 Although there are a large number of literature studies in which lithium was investigated as an age indicator for dwarf stars \citep[e.g.][]{Sestito05, Carlos16, Carlos19, StanfordMoore20, Jeffries23, Martos23, Rathsam23, Weaver24}, there is a lack of studies in which lithium was investigated as an age inference method for red giant stars divided into evolutionary phases. As was shown in Subsect.~\ref{Li-evol}, the lithium abundances change as a star evolves along the RGB. Thus, it is interesting to examine the potential of using lithium abundance to estimate stellar ages, similar to how this is done with, for example, the [C/N] abundance ratio.

The physics changing lithium is fundamentally different from that affecting carbon and nitrogen. The temperature at which lithium is destroyed is only 2.5~MK \citep[e.g.][]{Karakas14}, while the CN cycle converts carbon to nitrogen at temperatures around 15~MK \citep{Jin26}. This means  that for C and N abundances to be altered, much deeper layers are needed to be reached, while lithium is destroyed even in relatively shallow layers. 
The different stellar rotational velocities on the main sequence  can lead to larger differences of $A$(Li) than of [C/N] (e.g. \citealt{Charbonnel10}). 
Lithium, on the other hand, is not only destroyed but can be replenished by, e.g. the Cameron-Fowler mechanism, planet engulfment, or other scenarios \citep{Cameron71, Siess99, AguileraGomez16, Magrini21c}. 
Having all these differences in mind, we do not expect lithium to provide a better, more confined chemical clock than [C/N], however, age inference from $A$(Li) in giant stars is also anticipated.
 
With this aim, we expanded our sample of OCs by adding additional clusters from two other studies in which evolutionary phases of giants were determined, or we did that in this work. 
Thus, we added 44 $Gaia$-ESO survey OCs, for which stellar evolutionary stages were determined by \citet{Tautvaisiene25}. For this sample, we extracted Li abundances from the final $Gaia$-ESO survey catalogue \citep{Hourihane23}. Like for our clusters, for the $Gaia$-ESO survey clusters we collected ages from \citet{Dias21}. Only for Br\,21, NGC\,2158, and NGC\,6404 ages were taken from \citet{Cantat-Gaudin20b}. For the first two clusters, the ages were not provided in \citet{Dias21}, and for the third the age was peculiarly low.

The second additional study that we used in the work is by \citet{Zhang22}, in which lithium abundances were determined for stars in 16 OCs. For 12 of these clusters, \citet{Curjuric26} provided stellar evolutionary phases, so we crossmatched these two works. For these 12 clusters, the ages were also collected from \citet{Dias21}.

As we and \citet{Zhang22} provided NLTE Li abundances, we calculated the NLTE corrections for the $Gaia$-ESO survey clusters in the same way as in our work.  
Finally, we excluded stars with the upper limits of lithium abundances. We have also discarded the barium star of NGC\,5822\,201 and the lithium enhanced star NGC\,5822\,240 from this analysis as well as the Li-rich star Berkeley\,21\,50 in the $Gaia$-ESO sample. We then averaged Li abundances of stars in the same evolutionary phase in each cluster. The final list contains 58 open clusters. 

\begin{figure}
   \centering
   \includegraphics[width=0.48\textwidth]{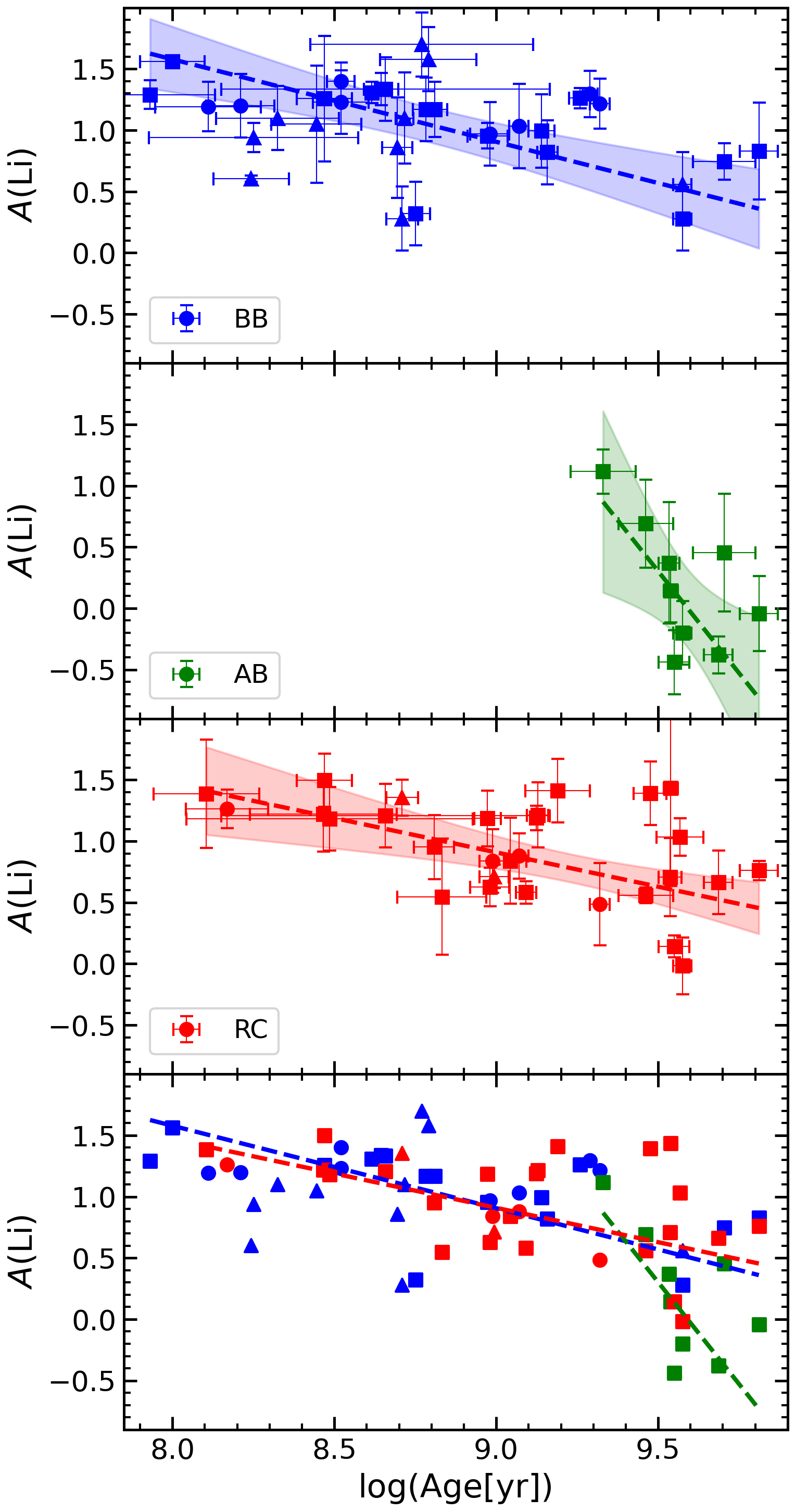}
   \caption{$A$(Li) abundances versus age in three different stellar evolutionary phases. The blue symbols mark cluster stars that are below the RGB luminosity bump, the green symbols are for stars that are above the RGB luminosity bump, and the red symbols -- red clump stars of a cluster. Results from this study are marked as dots, from $Gaia$-ESO -- as squares, and from \citet{Zhang22} -- as triangles. The lines are linear fits for the corresponding samples of stars, while the shadowed zones show the 95\% confidence intervals.}
              \label{lithium-age-all}%
\end{figure}

Figure \ref{lithium-age-all} shows the $A$(Li)$_{\mathrm{NLTE}}$ versus age dependencies for the averaged Li abundances of BB, AB, RC cluster stars. We fit the data using orthogonal distance regression (ODR), taking into account uncertainties in both log(Age[yr]) and $A$(Li) values. In Table~\ref{tab:Li-statistics}, statistical metrics for the three phases are presented. The ODR fits and the Pearson Correlation Coefficients (PCC) are as follows:

\begin{itemize}

    \item
BB phase (36 OCs) \\
\vspace{-0.22in}
\begin{align}
{\rm \log\,Age = -1.486\,A(Li)} + 10.346, {\rm PCC=-0.37},
\label{eq:inner_logAge_YMg}
\end{align}

\item
AB phase (9 OCs)\\
\vspace{-0.22in}
\begin{align}
{\rm \log\,Age = -0.301\,A(Li)} + 9.591, {\rm PCC=-0.61},
\label{eq:solar_logAge_YMg}
\end{align}

\item
RC phase (30 OCs)\\
\vspace{-0.22in}
\begin{align}
{\rm \log\,Age = -1.786\,A(Li)} + 10.623, {\rm PCC=-0.50}.
\label{eq:outer_logAge_YMg}
\end{align}

\end{itemize}

\begin{table}
\centering
\setlength{\tabcolsep}{3pt}
\caption{Statistical metrics of lithium--age relations. }
\label{tab:Li-statistics}
    \begin{tabular}{lccccccc}
    \hline
    \hline
    \noalign{\smallskip}
\multirow{2}{*}{Phase} &\multicolumn{2}{c}{Pearson}\ & \multicolumn{2}{c}{Spearman}\ &\multirow{2}{*}{$R^{\text{2}}$}  &  \multirow{2}{*}{RMSE}&  \multirow{2}{*}{N}\\
  & $r$ & $p$ & $\rho$ & $p$ &  &  &\\
             \hline
   \noalign{\smallskip}
                   \noalign{\smallskip}
BB	&	$-0.369$    &	$0.027$ &	$-0.362$ &	$0.030$ & $-0.189$  & $0.367$& $36$\\
AB 	&	$-0.608$	&	$0.083$&	$-0.550$ &	$0.125$ & 	$0.192$& $0.439$ & $9$\\
RC 	&	$-0.498$	&	$0.005$&	$-0.420$ & $0.021$  & $0.199$ & $0.343$ & $30$\\
    \hline
\end{tabular}

\end{table}

For the RGB BB stars, a negative correlation between lithium abundance and stellar age is observed, with Pearson and Spearman coefficients of \(r=-0.369\) and \(\rho=-0.362\) respectively. Both correlations are statistically significant (\(p=0.027\) and \(p=0.030\)), showing that younger BB stars tend to preserve higher lithium abundances compared to older objects. This trend is consistent with expected evolutionary behaviour, where low-mass stars, hence older, have deeper convective envelopes and experience stronger lithium depletion \citep{Mallik99}. However, the negative coefficient of determination (\(R^2=-0.189\)) indicates a poor predictive performance of the ODR relation when evaluated using vertical residuals and therefore cannot be conventionally interpreted  as the fraction of lithium variation explained by age. The regression residuals (RMSE = 0.367~dex) indicate that stellar age alone does not fully account for the observed variation in lithium abundance. Therefore, BB stars indicate that lithium contains some age information, but it acts only as a relatively low-precision chemical clock.

The investigated RGB AB stars exhibit a moderate negative trend of lithium vs. age with Pearson (\(r=-0.608\)) and Spearman (\(\rho=-0.550\)) correlations indicating increased lithium abundances with decreasing age. However, the relatively high \(p\) values (Pearson \(p=0.083\), Spearman \(p=0.125\)) show that this relation is not statistically significant for the current sample. The coefficient of determination (\(R^2=0.192\)) indicates that the ODR relation provides only a limited description of the observed variation in lithium abundance, suggesting that other effects may also contribute to the distribution of lithium in this phase. This is supported by RMSE \(=0.439\)~dex. This scatter is probably due to both intrinsic stellar variations (e.g. efficiency of extra mixing mechanisms) and analysis uncertainties (e.g. uncertainties in \(T_{\rm eff}\), which strongly affect  the 6708~\AA\ line). Therefore, while in the AB phase sample a negative correlation between lithium abundance and age exists, a larger sample is required to establish a statistically significant lithium-age relation for AB stars.

The RC stars show a moderate and statistically significant negative correlation between lithium abundance and stellar age (Pearson \(r=-0.498\), \(p=0.005\), Spearman \(\rho=-0.420\), \(p=0.021\)). The relatively low coefficient of determination (\(R^{2}=0.199\)) indicates that the ODR relation provides only a limited description of the observed lithium abundance variation, while RMSE \(=0.343\)~dex indicates considerable scatter around the relation. Such metrics indicate that stars reaching the red clump still preserve in Li abundances the information about previous stages. However, a considerable scatter reflects the multiple effects that influence the lithium abundance throughout the stellar evolution, age being one of them. Overall, RC stars in the lithium abundance retain age information and, as in BB stars, can work only as a quite weak chemical clock.

Among the evolutionary phases examined, BB and RC stars exhibit a  statistically significant negative correlation between the lithium abundance and age, while more data is needed to draw a more conclusive proof for AB stars. However, low $R^{2}$ and high RMSE in all three evolutionary phases show that lithium abundance is influenced not only by age but also by various other processes, e.g., progenitor mass, metallicity, rotational history, thermohaline- and rotation-induced mixing efficiency, observational uncertainties, and other factors \citep{Charbonnel10, Lagarde12}. 

In the bottom panel of Fig.~\ref{lithium-age-all}, we see a rather interesting phenomenon. In the old low-mass stars, the Li abundances in RC stars are similar to or higher than those of BB stars and not lower than in less evolved AB stars. This leads us to the idea that the helium flash or some phenomenon near the RGB tip may increase lithium abundance. 
There are several suggested mechanisms, which may be responsible for this enrichment (see Sect.~\ref{sec:introduction}). In \citet{Kumar20}, the suggested idea was that all low-mass stars should experience this, while in \citet{Magrini21c}, arguments have been provided that only a substantial fraction of low-mass stars, not all, show this phenomenon. 
Addressing this question, we can see in Fig.~\ref{lithium-age-all} that in older OCs (log($t$)~>~9.5), hence, with the turn-off mass lower than ~2\,$M_{\odot}$, AB objects show a smaller $A$(Li) abundance compared to BB stars. However, in the majority of RC stars these lower abundances are not retained but again show enhanced values, similar or even larger to those in the BB stars. We pointed our attention to NGC\,2141, observed in the $Gaia$-ESO survey, which has Li abundance determinations in two AB stars close to the tip of RGB and 15 RC stars. The Li abundance in the AB stars of this cluster is equal to $0.26\pm 0.02$~dex, while in 9 RC stars it is enhanced to $0.52\pm 0.08$~dex and in other 6 RC stars the Li abundances are lower than in the AB stars. Thus, our results support the finding that in the low-mass regime a substantial fraction, but not all, RC stars show enhanced $A$(Li) compared to AB stars.

With a rather large sample of clusters, we see that lithium can work as a lower-precision chemical clock, however, the evolutionary phases of stars have to be taken into account. Furthermore, a larger sample of clusters with lithium detection and evolutionary phases derived is needed to better constrain the relation between Li abundance and age and may potentially identify the reasons for outlier lithium values.

\subsection{$^{12}\text{C}/^{13}\text{C}$ and $\text{C}/\text{N}$ ratios}

\begin{figure}
   \centering
   \includegraphics[width=0.5\textwidth]{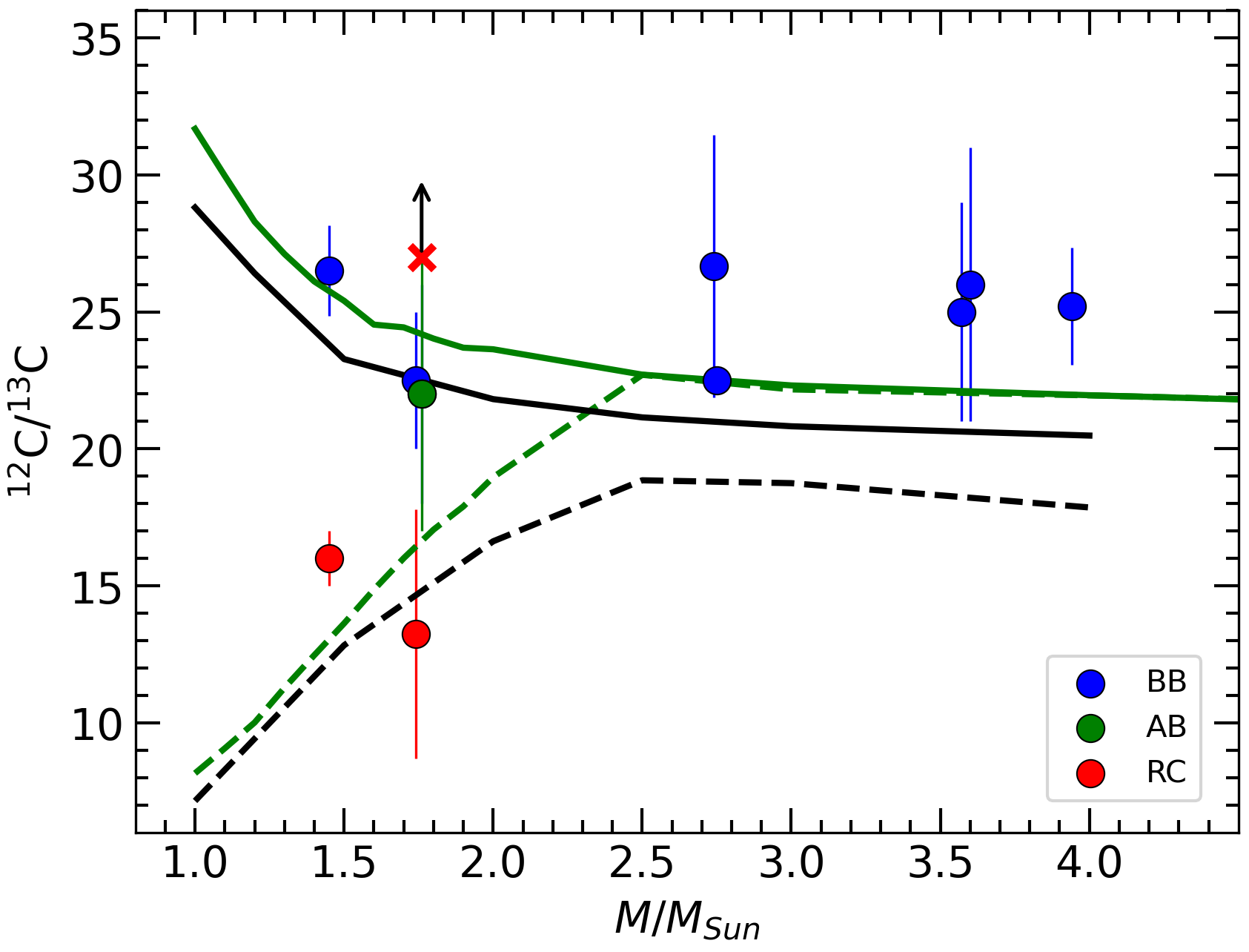}
   \includegraphics[width=0.5\textwidth]{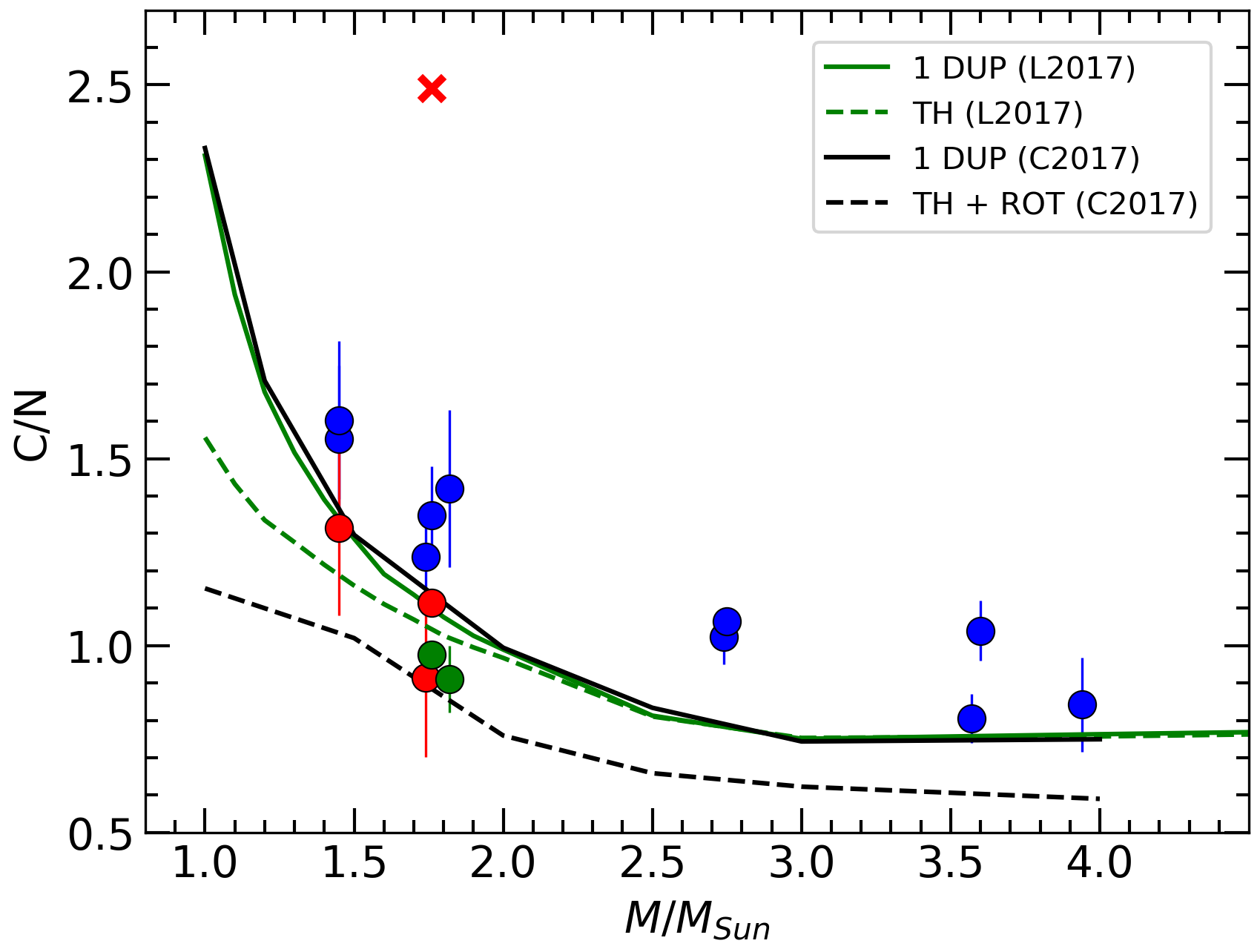}
   \caption{Mean values of $^{12}\text{C}/^{13}\text{C}$ (top) and C/N (bottom) ratios in investigated clusters as a function of turn-off masses of the corresponding clusters. The red circles mark the red clump stars, the blue circles are for giants below RGB bump, green -- above RGB bump. The blue cross marks the barium star. The arrow symbol indicates the upper limit of $^{12}\text{C}/^{13}\text{C}$ in the barium star. The solid green line represents the 1DUP model, and the dashed green line -- minimal values of the thermohaline-induced extra mixing (TH) model (both from \citealt{Lagarde17}). The solid black line marks the 1DUP model, and the dashed black line -- minimal values of the thermohaline- and rotation-induced extra mixing (TH+ROT) model (both from \citealt{Charbonnel17}).}
              \label{12c13cCN}%
\end{figure}

Fig.~\ref{12c13cCN} shows the mean of $^{12}\text{C}/^{13}\text{C}$ and C/N ratios vs. mass of each group (BB, AB or RC) in each cluster, as well as theoretical models from \citet{Lagarde17, Charbonnel17}. The results for the barium star NGC\,5822\,201 are also shown as the red cross. The C/N ratio in this star differs from those of other BB stars in NGC\,5822. For the $^{12}\text{C}/^{13}\text{C}$ ratio, only the lower limit value was determined in our work. 

The BB group, on the $^{12}\text{C}/^{13}\text{C}$ and C/N versus mass graphs, exhibits higher $^{12}\text{C}/^{13}\text{C}$ and C/N values than AB and RC in the same mass range. As expected, this supports the fact that these stars did not experience the extra mixing processes. The separation between the BB and the more evolved groups is particularly evident in $^{12}\text{C}/^{13}\text{C}$, which is a sensitive tracer of the transport of CN-processed material from the stellar interior to the surface. 
Overall, our results support the models that in stars after the 1DUP $^{12}\text{C}/^{13}\text{C}$ and C/N decreases and this reduction depends on stellar mass. 

As in our sample we have only 3 AB stars belonging to open clusters NGC\,3960 and NGC\,5822 it is hard to draw more definite conclusions. 
The AB stars of both clusters in the C/N vs. mass graph support the thermohaline- and rotation-induced mixing model, indicating that additional mixing processes have already started after the RGB luminosity bump. 
We determined the ratio $^{12}\text{C}/^{13}\text{C}$ only for NGC\,5822\,1. For other AB stars, the lines of $^{13}\text{C}^{14}\text{N}$ were too weak for trustful analysis. The value of the $^{12}\text{C}/^{13}\text{C}$ ratio of $22\pm 5$ is close to the 1DUP model; however, within uncertainties, it  also agrees with the model including the thermohaline-induced mixing. Other  $^{12}\text{C}/^{13}\text{C}$ determinations for NGC\,5822\,1 include 15, 13, 16, and 24 by \citet{Luck94}, \citet{Smiljanic09}, \citet{Pena-Suarez18}, and \citet{Holanda26}, respectively. The spread between the $^{12}\text{C}/^{13}\text{C}$ values illustrates the difficulty in determining the carbon isotope ratio.

The RC stars, which have already undergone extra mixing after the luminosity bump and helium ignition in their cores, show lowered $^{12}\text{C}/^{13}\text{C}$ values and agree equally well with both the thermohaline-induced and thermohaline- and rotation-induced models. Compared with BB stars, their systematically lower $^{12}\text{C}/^{13}\text{C}$ ratios therefore provide further evidence that substantial internal mixing has occurred during their previous RGB evolution. In the C/N vs. mass graph, RC stars also lie below the BB stars indicating extra mixing effects in their atmospheres. 

In general, comparison with theoretical models demonstrates that the surface abundances of the $^{12}\mathrm{C}/^{13}\mathrm{C}$ and C/N ratios are strongly affected by the evolutionary phase of giant stars. Therefore, combining stars from different evolutionary phases into a single sample may introduce additional scatter and weaken the age-abundance relation. For this reason, evolutionary phase separation is essential when [C/N] ratios are used as chemical clocks.

\subsection{[C/N] versus age relation}

After dividing stars into different evolutionary phases, we then computed the [C/N] versus age dependency using the ODR linear regression fit for only BB stars in our sample, since the numbers of AB and RC stars were too small. From the [C/N] vs. age analysis, we also discarded the barium-rich star NGC\,5822\,201 as its carbon abundance is anomalously high.
The [C/N]--age relation for the BB stars in 10 OCs is described by the following relation:

\begin{itemize}

    \item[]
\vspace{-0.22in}
\setlength{\abovedisplayskip}{0pt}
\setlength{\abovedisplayshortskip}{0pt}
\begin{align}
{\rm \log\,Age = 5.208\,[C/N]} + 11.589, {\rm PCC=0.94}.
\label{eq:bb-cn}
\end{align}
\end{itemize}

\begin{figure}
   \centering
   \includegraphics[width=1.0\columnwidth]{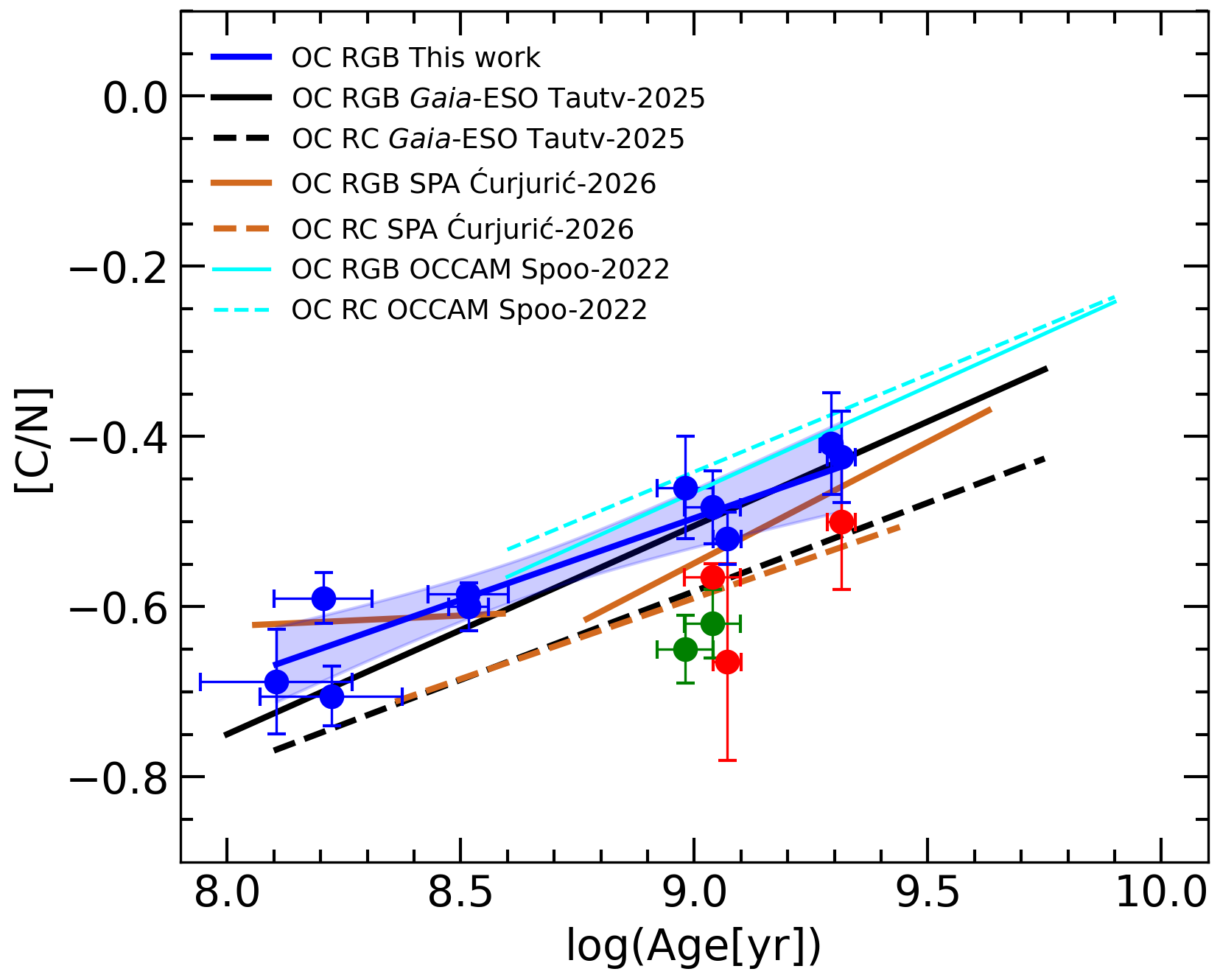}
   \caption{[C/N] ratios versus age in clusters of this work are compared to published [C/N]--age relations. The blue circles mark the mean values of stars below the RGB bump (BB) from this work, the green circles -- stars above the RGB bump (AB), and the red circles -- red clump (RC) stars. The solid blue line represents a linear regression fit to the BB stars in our sample clusters, with the shaded area marking the 95\% confidence interval. The black solid and dashed lines mark the BB and RC fits from \citet{Tautvaisiene25}, respectively. The brown solid and dashed lines mark the BB and RC fits from \citet{Curjuric26}, respectively. The solid and dashed cyan lines represent the linear fits for RGB and RC stars from \citet{Spoo22}, respectively.
   }
              \label{cnage}%
\end{figure}

In Fig.~\ref{cnage}, we show the [C/N] vs. age relation obtained for the BB stars in our work and the relations obtained in other studies of OCs with stars divided according to evolutionary stages. In the graph, we plot the RGB and RC relations of \citet{Spoo22}, where 49 open clusters from the Open Cluster Chemical Abundances and Mapping (OCCAM) survey were used to construct the linear fits using the Apache Point Observatory Galactic Evolution Experiment survey (APOGEE) Data Release 17. We also compared our results with the RGB and RC fits from \citet{Tautvaisiene25}, where 44 OCs from the $Gaia$-ESO survey were used. Finally, we compared our results with the RGB and RC fits from \citet{Curjuric26}, where they were constructed  using 28 open clusters from the Stellar Population Astrophysics (SPA) programme.

Within the uncertainties, our BB star data and the ODR fit most strongly support the BB trend reported by \citet{Tautvaisiene25}. In the work by \citet{Curjuric26}, a split [C/N] versus age relation for BB stars was provided. For higher turn-off-mass clusters, they obtained an almost flat dependence, while for lower turn-off masses, they computed a clear positive [C/N] dependence on age. In the larger turn-off mass region, with five open clusters in our sample, we cannot completely rule out or confirm the flatness of this relation. However, at  lower masses, all five clusters in our sample lie above the relation of  \citet{Curjuric26}. Compared with the BB fit from \citet{Spoo22}, where five of our clusters overlap in terms of age range, the match is rather good.

Two of our OCs with RC stars lie exactly on the RC linear fits from \citet{Tautvaisiene25} and \citet{Curjuric26}, which are identical. The third RC value agrees with the relation within the uncertainty. Two clusters with AB stars of this work also better match the RC fits, showing that AB stars have already undergone the post-bump mixing. The relation with age for RC stars obtained in \citet{Spoo22} is almost the same as that of BB stars in their sample and is much higher than in studies  by \citet{Tautvaisiene25} and \citet{Curjuric26}. Observational data and theoretical models (c.f. \citealt{Lagarde17}) are inconsistent with such high [C/N] ratios in RC stars.  

In general, our results reinforce the conclusion that the [C/N] ratio is a promising age indicator. For BB stars, where stellar surface abundances are primarily determined by the first dredge-up, this study and those by \citet{Spoo22}, \citet{Tautvaisiene25}, and \citet{Curjuric26}, which are based on OCs, show a rather close agreement. For RC stars, the intercept of the [C/N]--age relations is systematically lower than for the lower-RGB stars. This is consistent with the expected evolution of carbon and nitrogen abundances in more evolved stars. We here stress the need for attributing stars into their evolutionary phases when trying to further develop [C/N] vs. age relations.

\subsection{Lithium versus $^{12}\text{C}/^{13}\text{C}$ relation}

Lithium abundances and \(^{12}\mathrm{C}/^{13}\mathrm{C}\) ratios  are the best tracers of stellar evolution. The evolution of the \(^{12}\mathrm{C}/^{13}\mathrm{C}\) ratio is more predictable and the observational data agree quite well with the theoretical predictions in this work and other studies \citep[][and references therein]{Lagarde2024}. Taking \(^{12}\mathrm{C}/^{13}\mathrm{C}\) ratios, as a reference of the extent of mixing in stellar atmospheres, it is worth investigating whether a correlation between lithium and the \(^{12}\mathrm{C}/^{13}\mathrm{C}\) ratio is present.      

 \citet{AguileraGomez23} measured lithium abundances and \(^{12}\mathrm{C}/^{13}\mathrm{C}\) in a sample of field stars and found no evident correlation between these two values. The vast majority of RGB stars in their sample only had upper limits of Li abundances between 0.4 and 0.7~dex and \(^{12}\mathrm{C}/^{13}\mathrm{C}\) ratios between 20 and 50. \citet{Carlberg16a}, based on stars in four OCs investigated in their work and three OCs investigated in \citet{Carlberg16b}, found a tendency for $A$(Li) to decrease as \(^{12}\mathrm{C}/^{13}\mathrm{C}\) decreases. However, a compilation of the $A$(Li) and \(^{12}\mathrm{C}/^{13}\mathrm{C}\) available at that time for OCs by \citet{Carlberg16b} does not show a clear correlation. Thus, in our work, we decided to address this question as well. 
 
\begin{figure}
   \centering
   \includegraphics[width=0.48\textwidth]{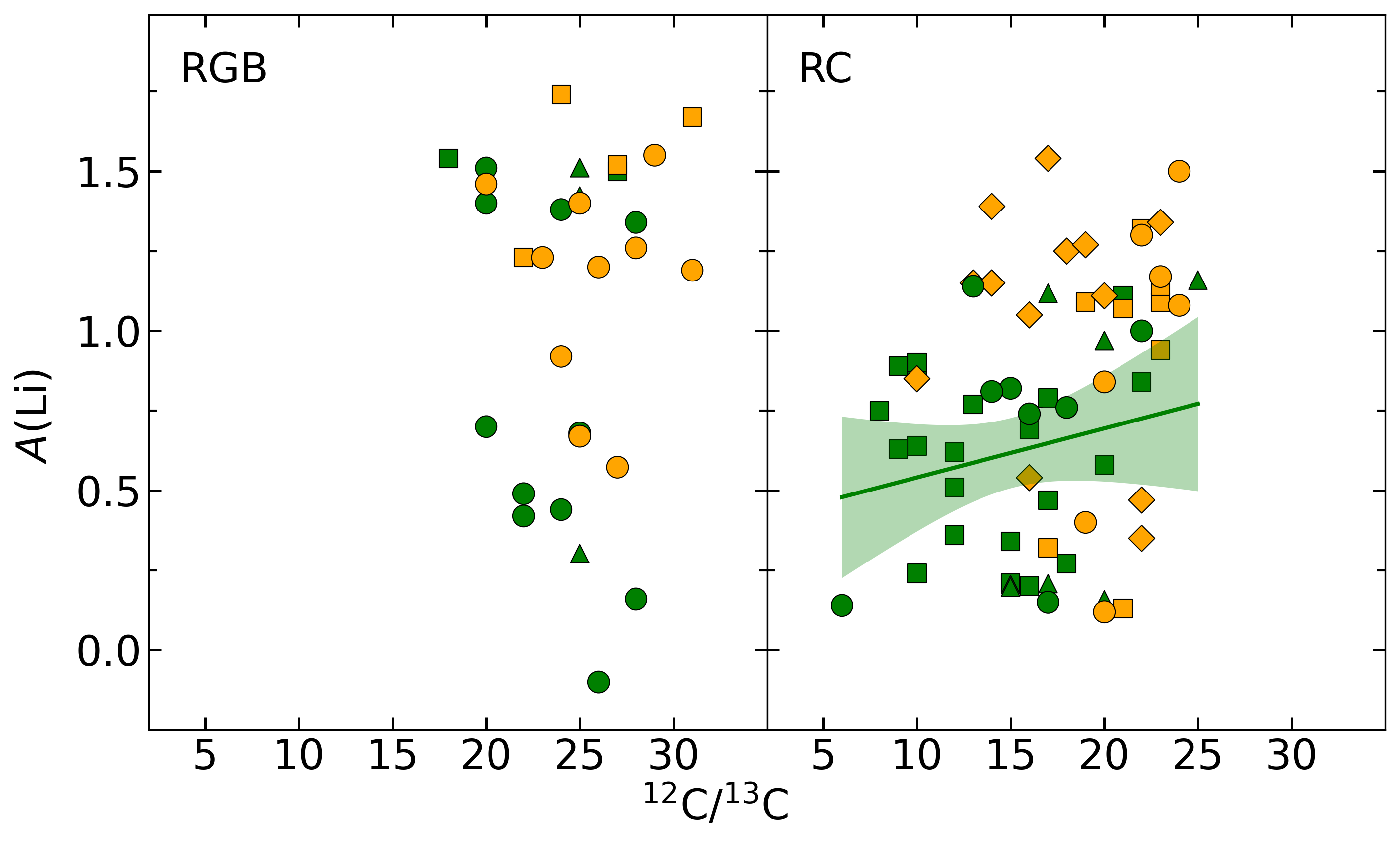}
   \caption{$A$(Li) vs. $^{12}\text{C}/^{13}\text{C}$ relations for giants of the lower part of the RGB (in the left panel) and the RC stars (in the right panel). The green symbols show stars in clusters with turn-off masses between 1\(M_\odot\) and 2\(M_\odot\) (inclusive), while the yellow ones -- those with masses above 2\(M_\odot\). The circles mark stars from this study, the triangles -- stars from \citet{Topcu15}, the squares -- stars from \citet{Carlberg16a, Carlberg16b}, and the diamonds -- stars from \citet{Holanda21, Holanda22} and \citet{Flaulhabe26}. The green solid line represents the linear fit to the stars with masses between 1\(M_\odot\) and 2\(M_\odot\) (inclusive). The shaded area marks the 95\% confidence interval.}
   \label{12c13cAli}
\end{figure}

In Fig.~\ref{12c13cAli} we show NLTE $A$(Li) vs. $^{12}\text{C}/^{13}\text{C}$ plots for RGB BB stars (left panel) and RC stars (right panel). 
The green symbols show stars in clusters with turn-off masses between 1\(M_\odot\) and 2\(M_\odot\) (inclusive), while the yellow symbols depict stars in OCs with masses higher than 2\(M_\odot\). 
We expanded the sample of stars investigated in our work with additional data from the literature, where A(Li), $^{12}\text{C}/^{13}\text{C}$ values were provided. 
We included data from \citet{BocekTopcu15}, \citet{Carlberg16a, Carlberg16b}, \citet{Holanda21, Holanda22}, and \citet{Flaulhabe26}. All of these studies except \citet{BocekTopcu15} provided NLTE lithium abundances. For lithium values from \citet{BocekTopcu15}, we have computed the NLTE corrections using the INSPECT database \citep{Lind09}.
In several studies, the evolutionary stages of stars were not provided, so we attributed them ourselves when it was possible. 

As we used the turn-off masses to separate stars into low- and intermediate-mass samples, we compiled values from the literature in the cases where they were not provided in the same work as the abundances. For Collinder\,110 we adopted the value of 1.9\(M_\odot\) from \citet{Carlberg14}, for NGC\,2506 -- 1.69\(M_\odot\) from \citet{Carretta04}, for NGC\,6583 -- 2\(M_\odot\) from \citet{Magrini10}, for NGC\,2423 -- 2.3\(M_\odot\) from \citet{vanderSwaelmen17}. Our sample contained only a few RGB AB stars and thus we did not include them in this analysis. We also excluded the barium star.

In the $A$(Li) vs. $^{12}\text{C}/^{13}\text{C}$ plot for RGB BB stars, it is evident that lithium depletion and changes in the carbon isotopic ratio do not  necessarily proceed at the same rate during the evolution before the RGB luminosity bump, especially due to the 1DUP. Such a wide spread of $A$(Li), with abundances roughly going from about 0 to 1.5~dex and higher in a quite narrow $^{12}\text{C}/^{13}\text{C}$ range, may indicate that different stars may already reach 1DUP with the different lithium content, for example, because of the different stellar rotational velocities on the main sequence \citep{Charbonnel10}. This emphasises that A(Li) and $^{12}\text{C}/^{13}\text{C}$ carry different complementary information about stellar evolution. This is true for both low- and intermediate-mass stars.

What is more interesting is the weak dependency of $A$(Li) vs. $^{12}\text{C}/^{13}\text{C}$ for low-mass ($\le2M_{\odot}$) RC stars (Pearson correlation coefficient $r=0.209$ and $p=0.22$). In RC stars with relatively low low carbon isotopic ratios, we can still see quite high Li $A$(Li) values. This may indicate that the lithium abundance does not completely correspond to the cumulative mixing history after 1DUP traced by $^{12}\text{C}/^{13}\text{C}$. This may hint at additional lithium enrichment scenarios as discussed in Sect.~\ref{sec:lithium-clock}.

\section{Conclusions}

In this work, we performed a high-resolution spectroscopic analysis of 50 giant stars belonging to 10 open clusters and determined the main atmospheric parameters, the abundances of Li, C, N, and O, and the $^{12}$C/$^{13}$C ratios. We investigated the effects of stellar evolution and internal mixing on Li, $^{12}$C/$^{13}$C, and C/N, separating the stars according to their evolutionary phase. To investigate the applicability of lithium as an age indicator in a wider age range, we complemented our measurements with data from the literature, compiling a final sample of 58 open clusters. To our knowledge, this is the first observational study that aimed to investigate the lithium–age relation in evolved open-cluster stars and separate them into below RGB luminosity bump (BB), above the RGB luminosity bump (AB), and red-clump (RC) evolutionary phases. We also examined the [C/N]--age relation in our cluster sample and compared it with calibrations in the recent literature. Our main conclusions are summarised below:
\begin{itemize}

\item The considerable star-to-star Li abundance scatter in the investigated open clusters shows that the lithium evolution cannot be described by the stellar evolutionary stage alone, as differences in the initial lithium abundance and rotational history may also play an important role. This scatter is evident in stars of different evolutionary phases. In older open clusters, the scatter in giants at the lower part of RGB could be caused by the rotation-induced mixing taking place on the main sequence and on the early post-main sequence. The scatter of Li abundances in red clump stars may be caused by the helium-flash and other processes, which increase the lithium abundance somewhere between the tip of RGB and the red clump. Although our sample of AB stars is small, we find differences in Li abundance as well.

\item Lithium abundance retains measurable age information in evolved open-cluster stars, but with a considerably large scatter. Statistically significant negative $A$(Li)--age correlations are found for below-bump and red-clump stars, whereas the relation for above-bump stars is not statistically significant in the examined sample of open clusters. The relatively low \(R^2\) values and the large residual scatter show that lithium is affected by several parameters in addition to age, including stellar mass, rotational history, initial lithium abundance, and the efficiency of internal mixing. Lithium can therefore be considered a lower-precision chemical clock, and its application requires the separation of stars by the evolutionary phase.

\item In the low-mass regime (log(Age[yr])~>~9.5), the above-RGB-luminosity-bump stars show lower $A$(Li) than the below-bump stars, whereas the majority red-clump stars exhibit enhanced lithium abundances, approaching or even exceeding those observed in the below-bump group. This behaviour supports the existence of additional lithium enrichment during the evolution from the RGB tip towards the red-clump phase in a rather large fraction of stars.

\item The observed \(^{12}\mathrm{C}/^{13}\mathrm{C}\) and C/N ratios confirm that the surface abundances of C and N in giant stars are strongly affected by stellar evolution. Below-bump stars generally show higher \(^{12}\mathrm{C}/^{13}\mathrm{C}\) and C/N ratios and are broadly consistent with first-dredge-up predictions, whereas stars above the RGB luminosity bump and in the red clump show lower ratios, consistent with the effects of additional mixing. These results demonstrate that the evolutionary phase must be taken into account when C/N-related quantities are used as age indicators.

\item The [C/N] ratio provides a strong age indicator for giant stars, particularly for stars below the RGB luminosity bump, where the surface composition is mainly determined by the first dredge-up and has not yet been altered by extra mixing. Our below-RGB-luminosity-bump cluster sample follows the general [C/N]--age behaviour found in previous studies. At the same time, the systematic abundance differences between below-bump, above-bump, and red-clump stars emphasise that a universal [C/N]--age relation should not be applied and the stellar evolutionary phase has to be taken into account. 

No trend is seen between $A$(Li) and  $^{12}\text{C}/^{13}\text{C}$ because the investigated RGB BB stars and intermediate-mass RC stars show a large spread in $A$(Li) throughout all   $^{12}\text{C}/^{13}\text{C}$ range. 
The low-mass RC stars($\le2M_{\odot}$) show a weak $A$(Li) versus  $^{12}\text{C}/^{13}\text{C}$ dependency and a large $A$(Li) spread. 
In RC stars with relatively low carbon isotopic ratios, we can still see quite high values of $A$(Li). This seems to indicate that the lithium abundance does not completely correspond to the cumulative mixing history after 1DUP traced by $^{12}\text{C}/^{13}\text{C}$. This suggests some additional event of lithium enrichment.

\end{itemize}



\begin{acknowledgements}
This research has made use of the WEBDA database, operated at the Department of Theoretical Physics and Astrophysics of the Masaryk University. This research used the SIMBAD database, operated at CDS, Strasbourg, France. VB, RS, AD, ŠM were supported by the DAINA project of the Polish National Science Center (Grant No. 2024/52/L/ST9/00220) and by the Lithuanian Research Council (Grant No. S-LL-24-4). Authors are grateful to the anonymous referee for the positive evaluation of this work. 
\end{acknowledgements}

\bibliographystyle{aa} 
\bibliography{references} 

\clearpage

\appendix

\twocolumn[{

\section{Colour magnitude diagrammes, parameters and abundances of investigated clusters} \label{appendix}

\begin{center}

\begin{tabular}{ccc}
\includegraphics[width=0.30\textwidth]{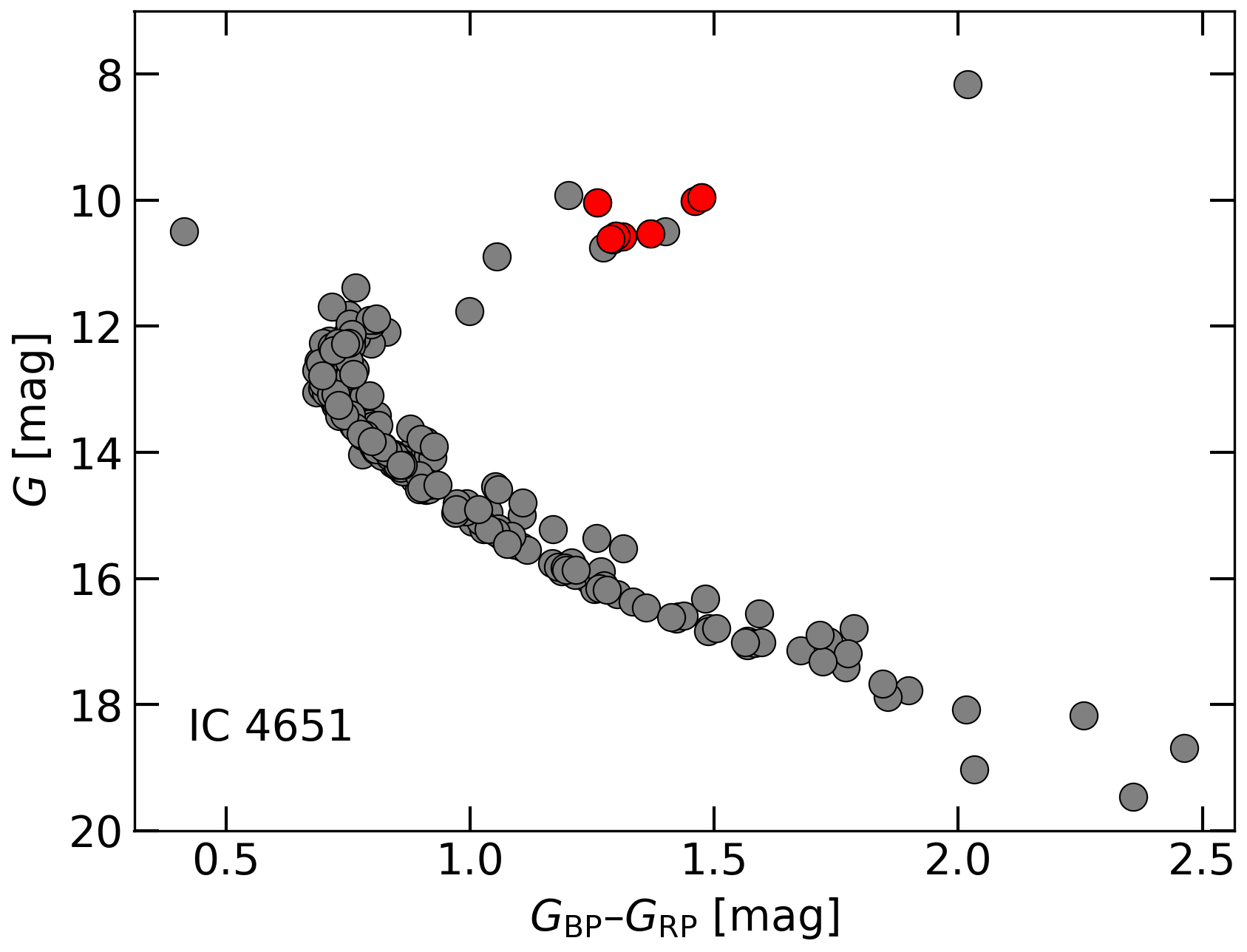}&
\includegraphics[width=0.30\textwidth]{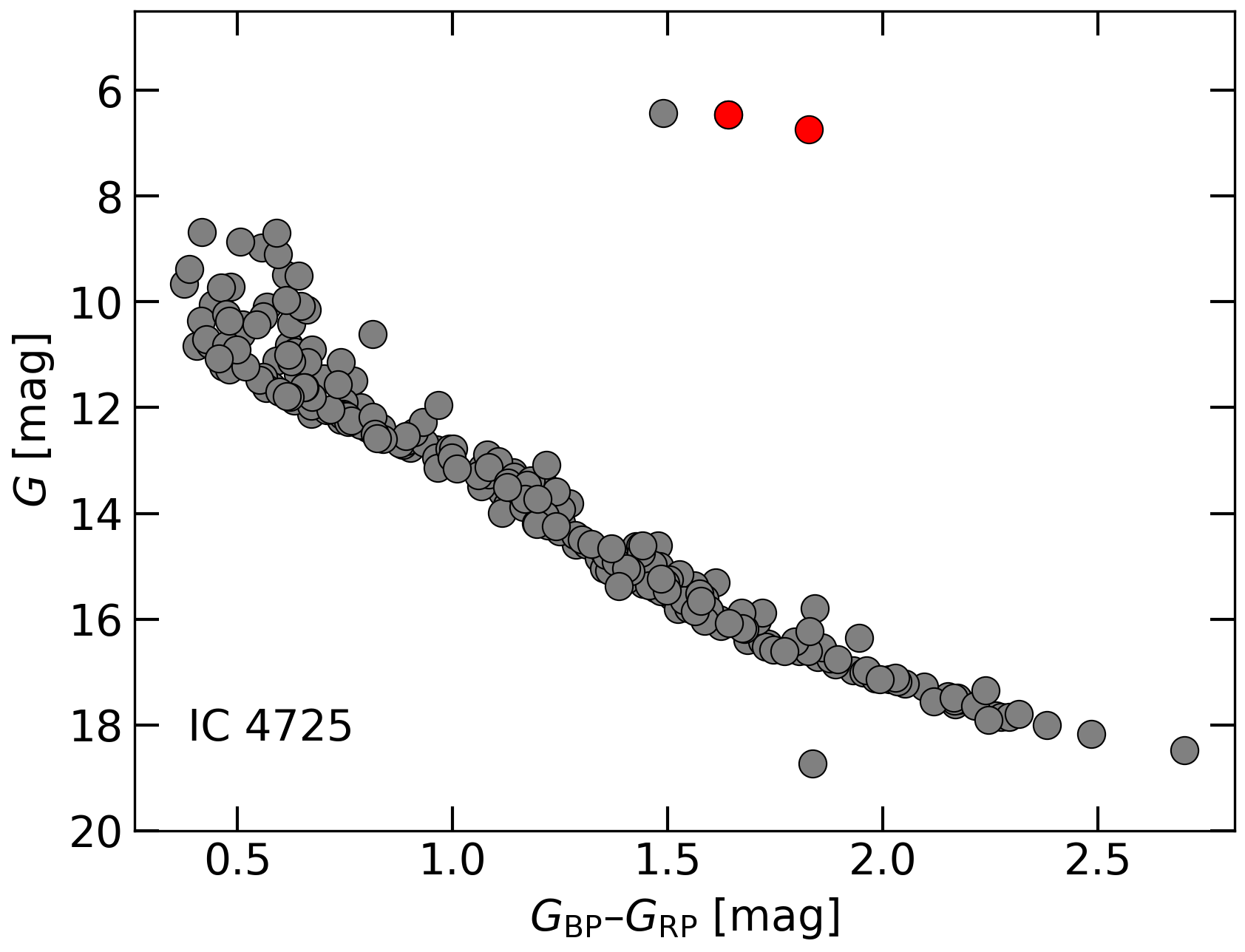}&
\includegraphics[width=0.30\textwidth]{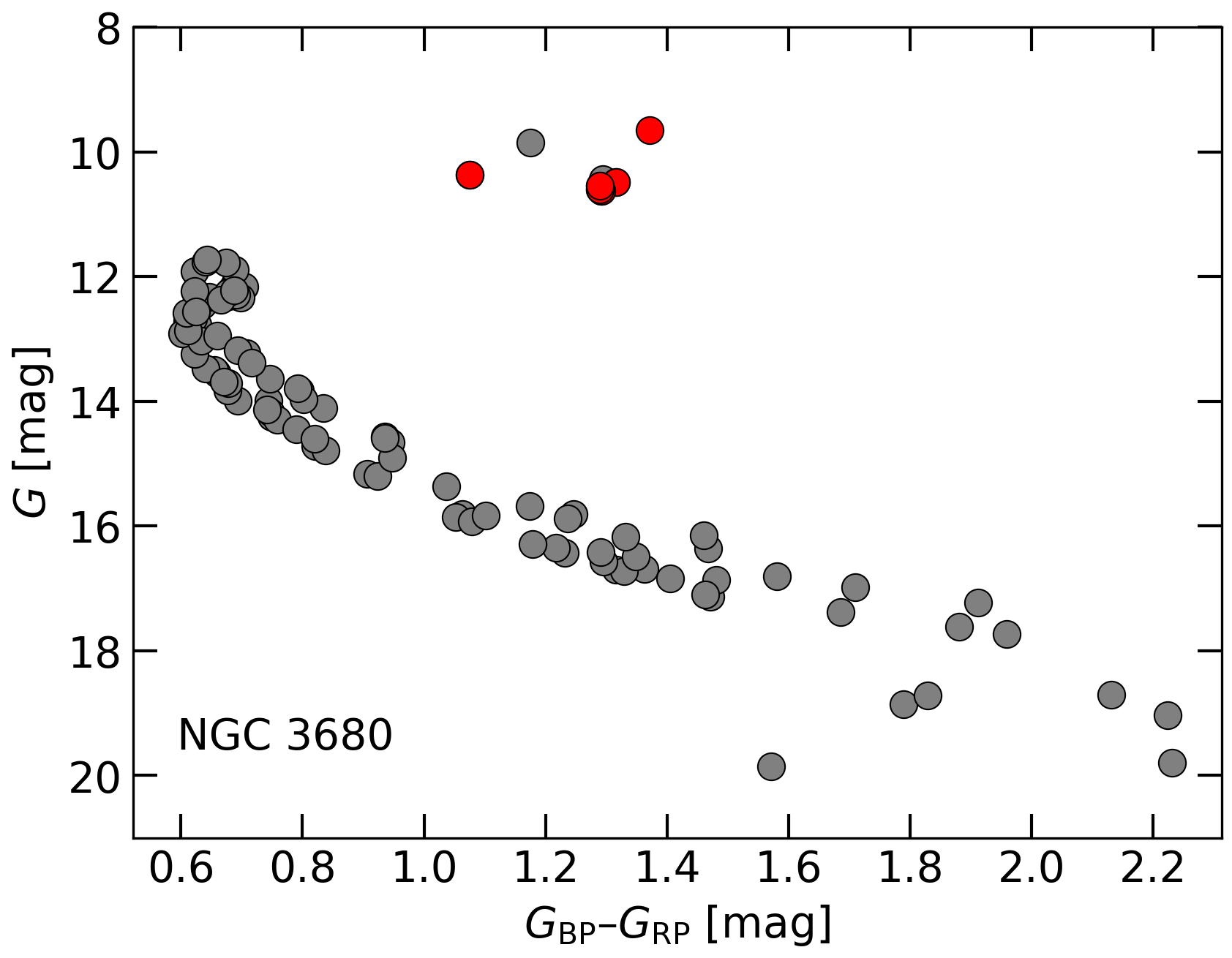}\\

\includegraphics[width=0.30\textwidth]{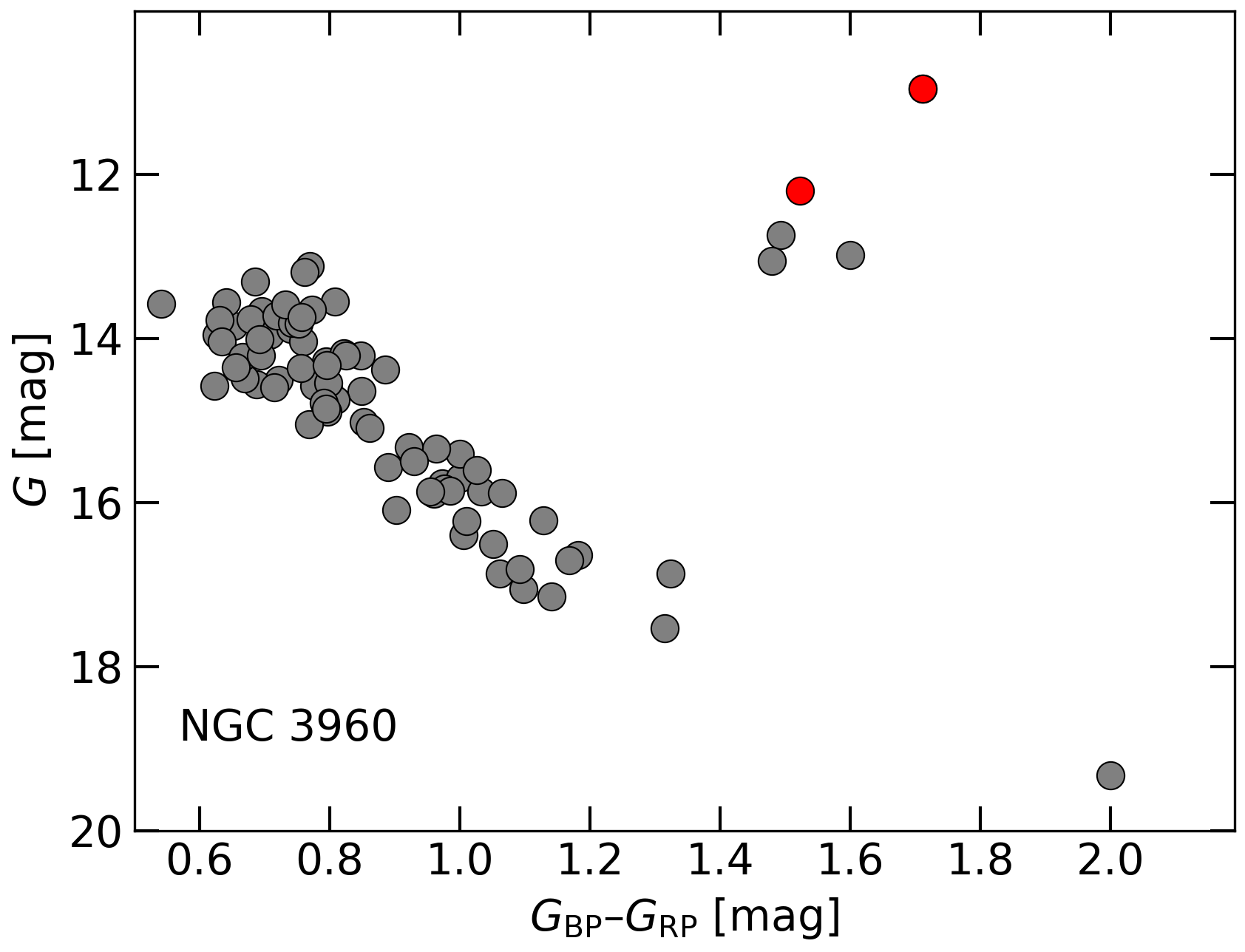}&
\includegraphics[width=0.30\textwidth]{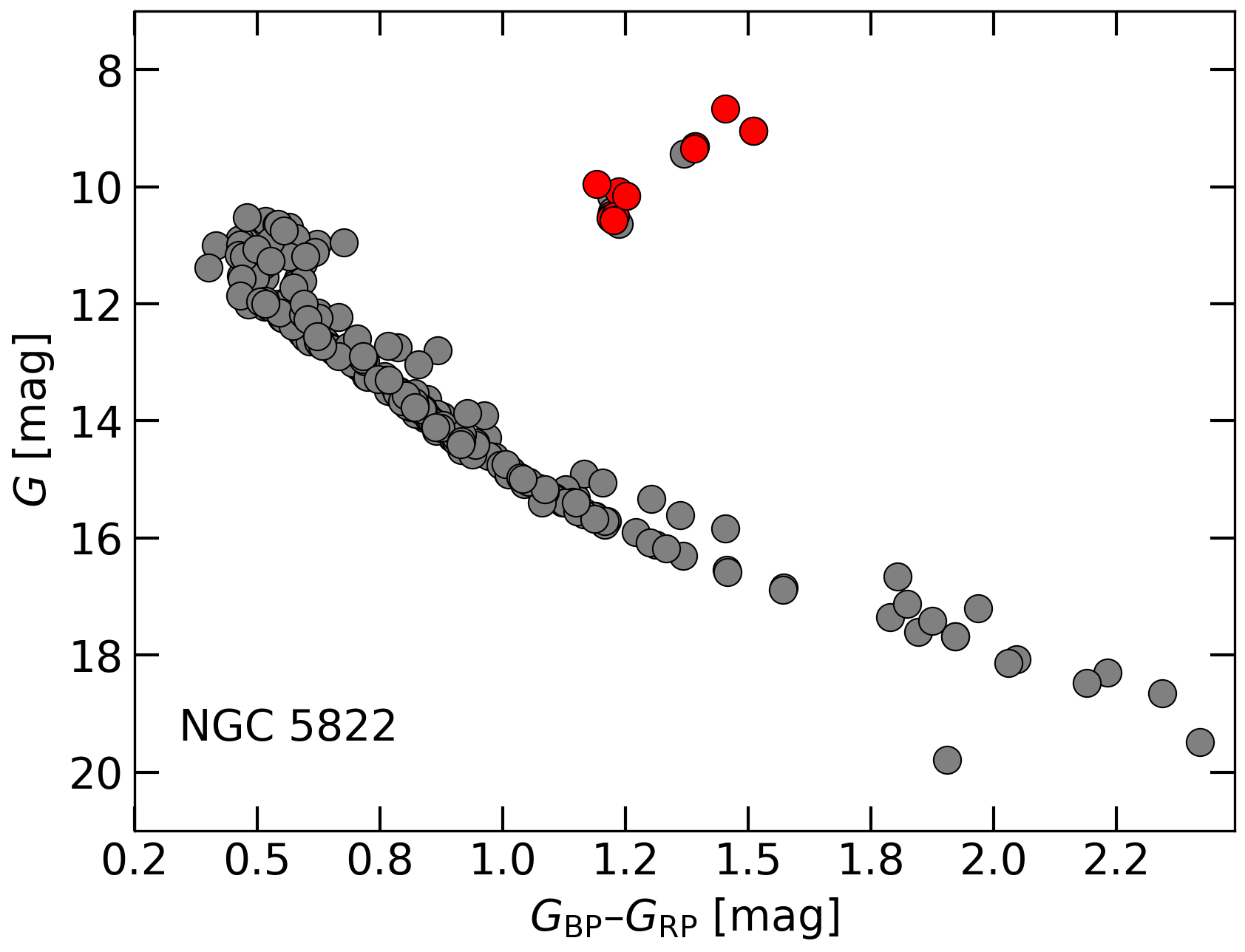}&
\includegraphics[width=0.30\textwidth]{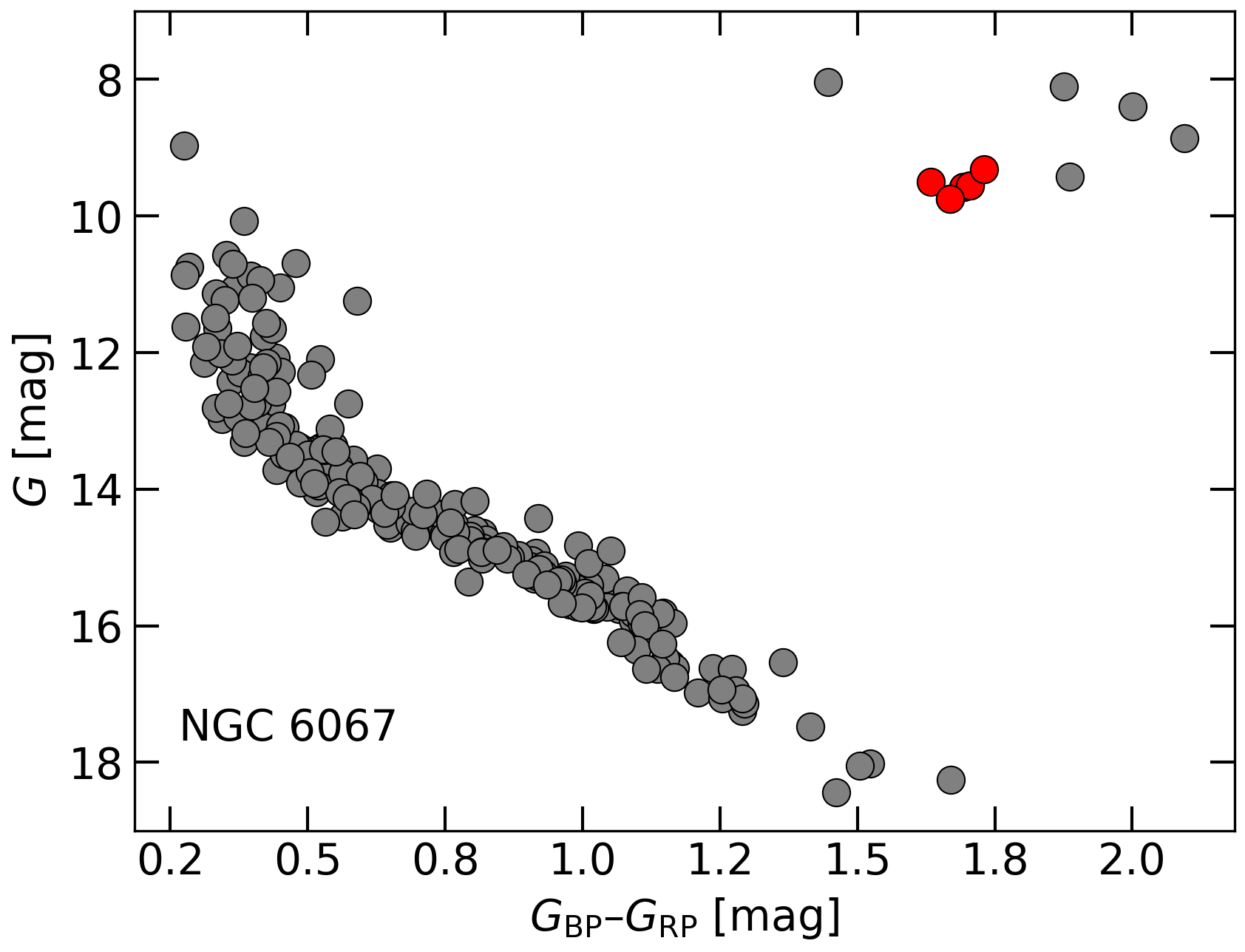}\\

\includegraphics[width=0.30\textwidth]{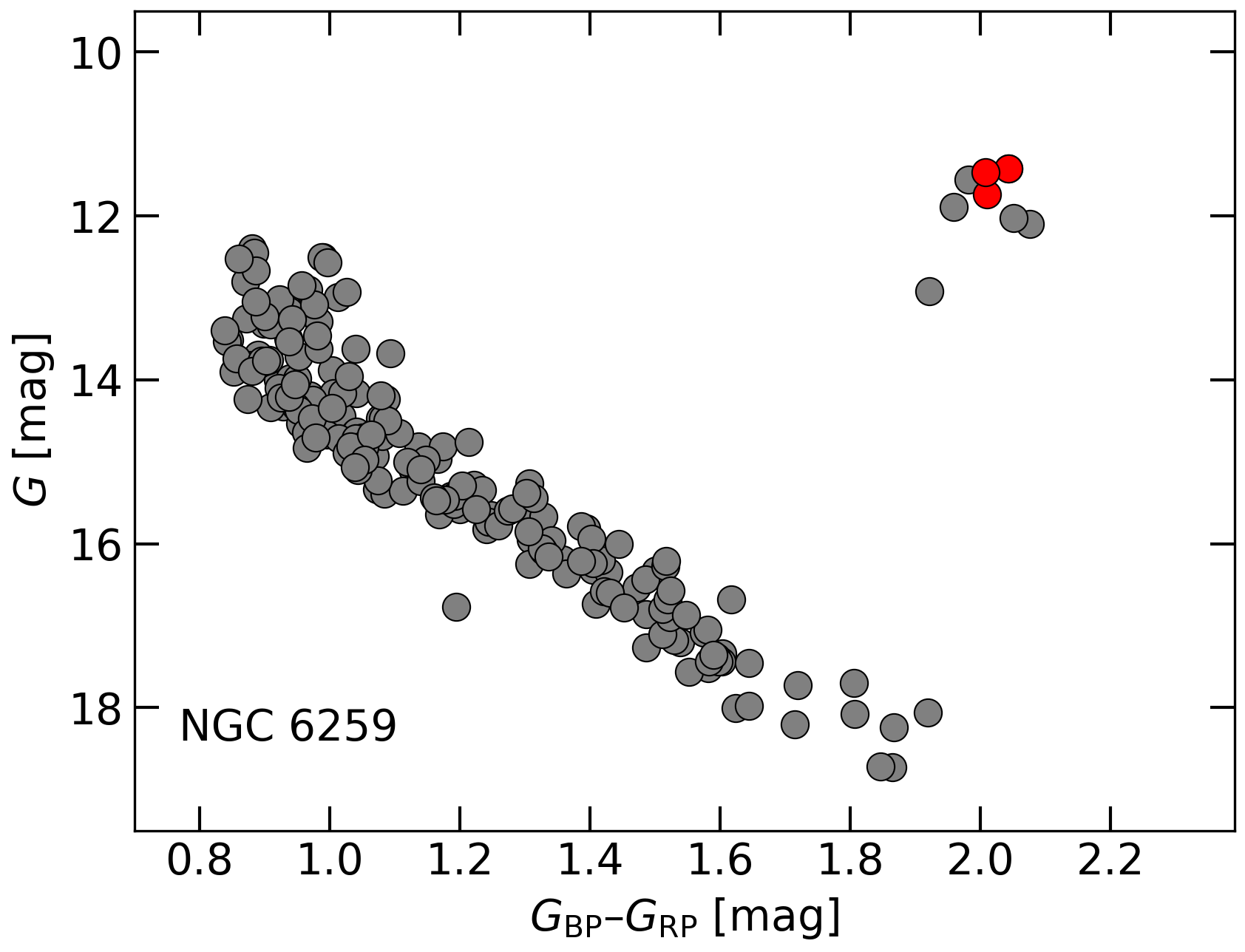}&
\includegraphics[width=0.30\textwidth]{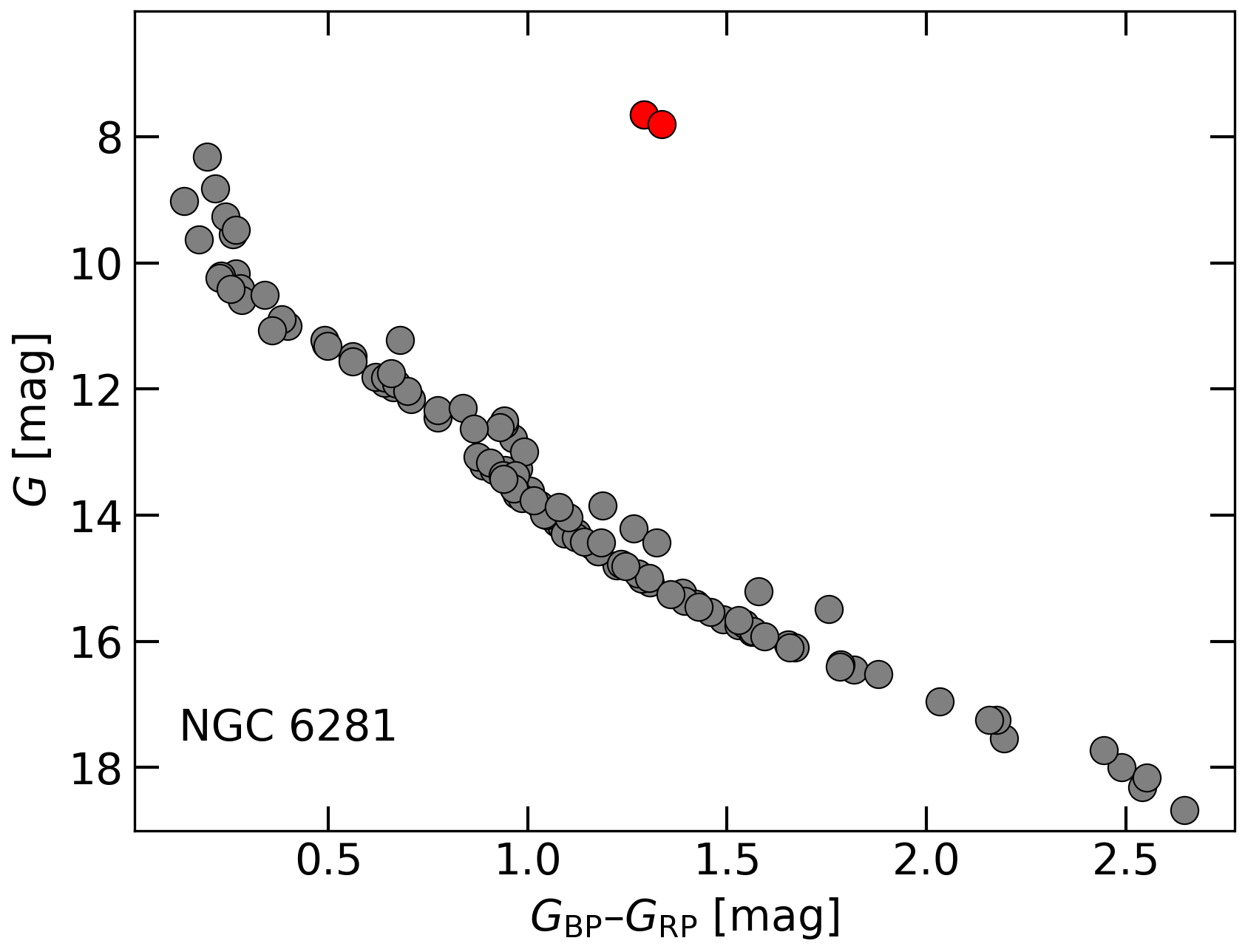}&
\includegraphics[width=0.30\textwidth]{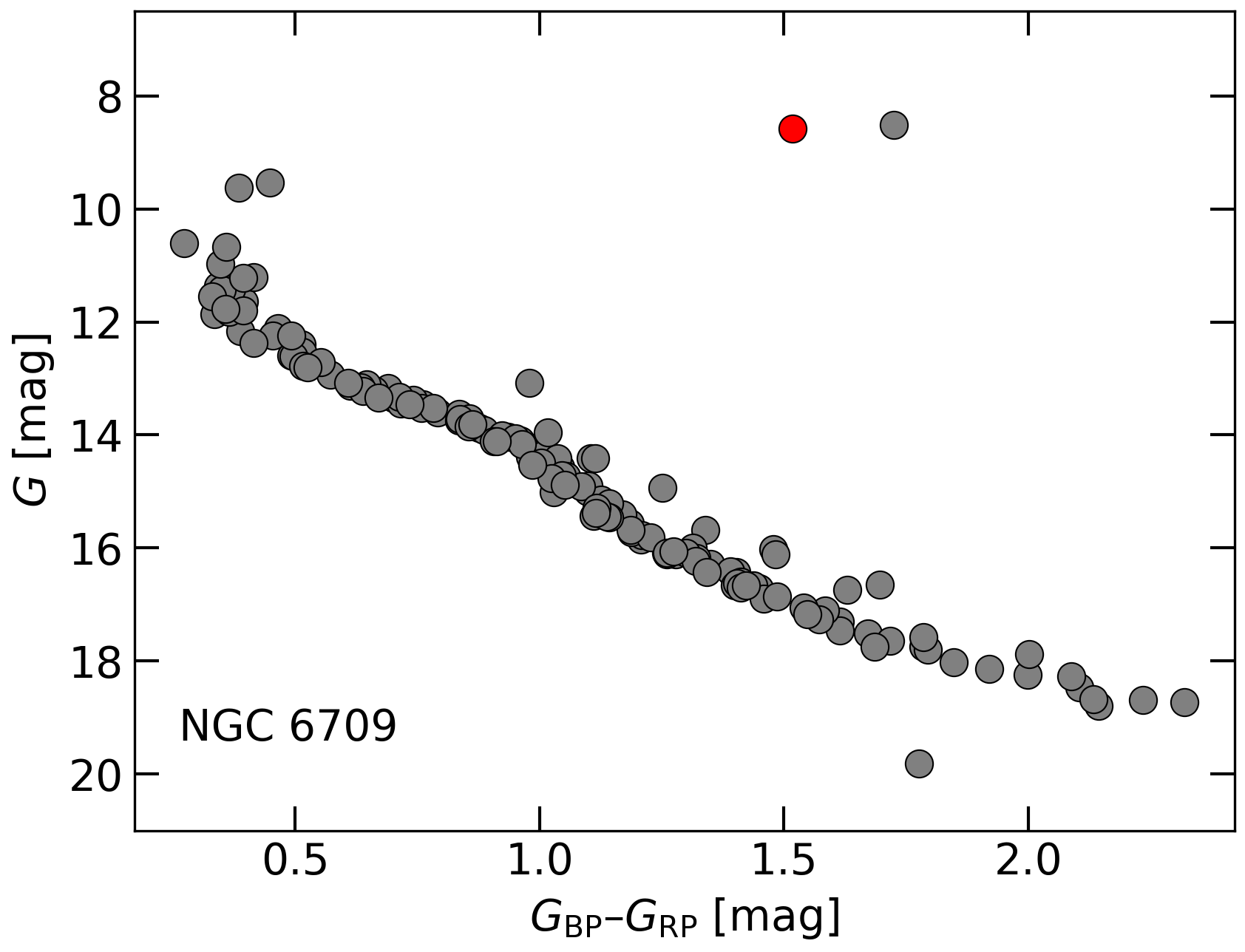}\\

\multicolumn{3}{c}{
\includegraphics[width=0.30\textwidth]{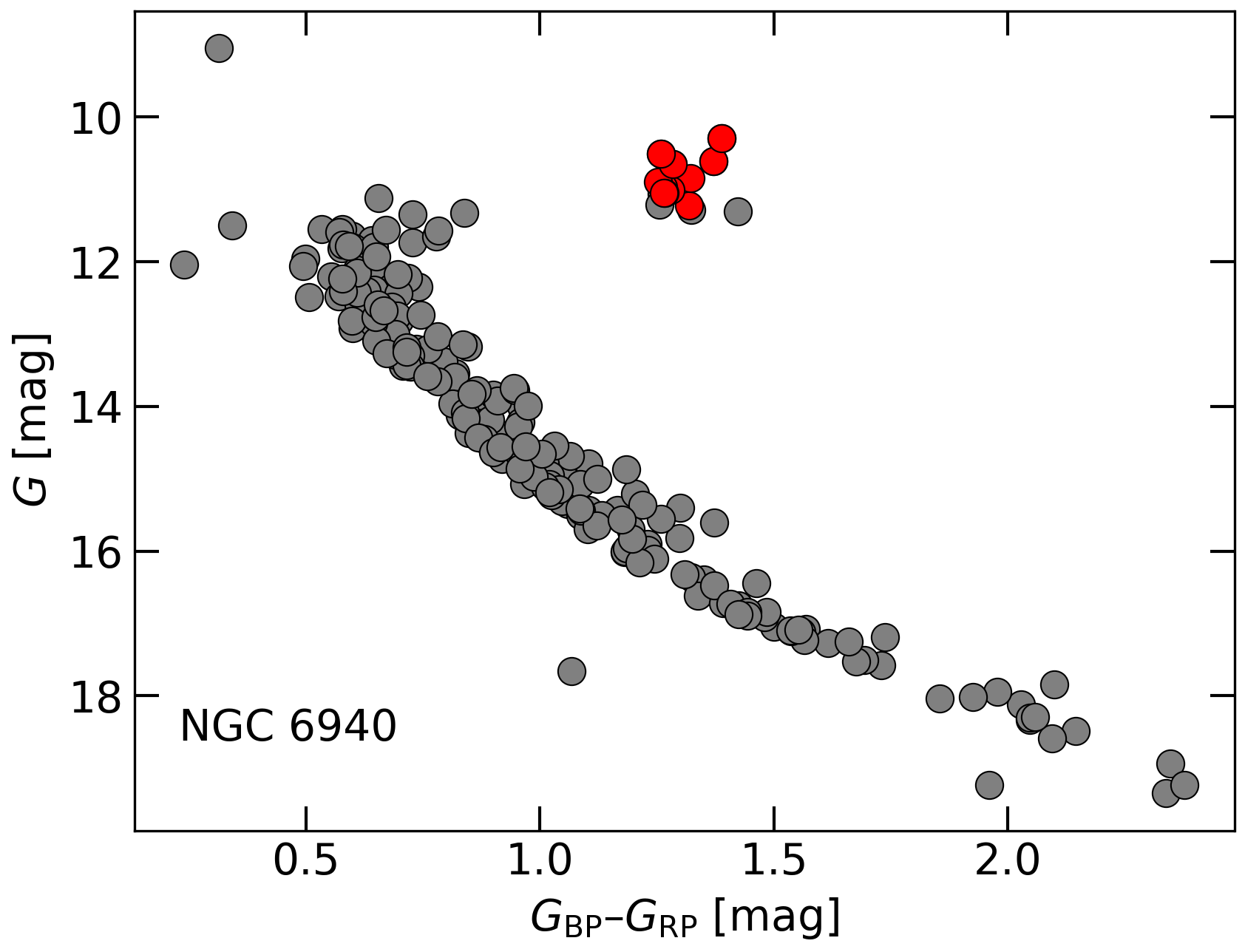}
} \\

\end{tabular}

\captionof{figure}{
Colour magnitude diagrammes of the investigated clusters from Gaia DR3 photometry \citep{Gaiadr3}. The red points mark the stars investigated in this study. The gray points show the cluster members of corresponding cluster. For gray dots, stars as members were selected if they had a membership probability $\geq$ 0.8 in the study by \citet{Hunt24}. In a case of red, dots, i.e., our programme stars, lowest probability was 49\,\%. Five our programme stars were missing in a study by \citet{Hunt24}, but we established them as members from other studies (see article text).
}
\label{CMD-clusters}
\end{center}
}]


\begin{table*}[t]
\centering
\caption{A list of analysed stars of our sample, their Gaia magnitudes and exposition times.}
\label{list_of_stars}

\begin{minipage}[t]{0.40\textwidth}
\vspace{0pt}
\raggedright
\normalsize
\addtolength{\tabcolsep}{-3pt}
\begin{tabular}{p{0.7cm}cccc}
\hline
\hline
ID & Gaia DR3 & $G$ & $G_{\rm BP-RP}$ & Exp.time\\
   &          & mag & mag & s\\
\hline
\hline

    \noalign{\smallskip}
    \multicolumn{5}{l}{NGC\,6940$^{1n}$}	\\
    \noalign{\smallskip}
28    &      1857093354284218624        & 11.22  &  1.32 &   1800  \\
30    &     1857476671523723904          & 10.61  &  1.37 &    1800  \\
67    &      1857474541224818048        & 10.84  &  1.32 &    1800  \\
87    &     1857478252061220096       & 11.01  &  1.28 &    1800  \\
101  &     1857484299385864832        & 10.97  &  1.26 &     1800  \\
105  &      1857458009880137728       & 10.30  &  1.39 &     1800  \\
108  &      1857461553227085056        & 10.89  &  1.25 &     1800  \\
132  &     1857481894204245504          & 10.65  &  1.28 &     1800  \\
138  &      1857460105824232448         & 11.05  &  1.27 &     1800  \\
139  &      1857461793756724608         & 11.05  &  1.26 &     1800 \\
152  &     1857466844638231296       & 10.51  &  1.26 &     1800  \\  
    \noalign{\smallskip}
    \noalign{\smallskip}
    \multicolumn{5}{l}{IC\,4651$^{2n}$}	\\
    \noalign{\smallskip}
6333    &      5949565621044529664        & 10.01  &  1.46 &     1800  \\
7646    &    5949565170038446592         & 10.03  &  1.26 &     1800 \\
8540    &      5949565895922433408        & 10.58  &  1.31 &     1800 \\
9025    &      5949553595104706560       & 10.56  &  1.30 &     1800 \\
9122    &     5949553973093167104        & 10.53  &  1.37 &     1800  \\
9791    &     5949577646955571712      & 9.96  &  1.47 &     1800  \\
14527    &      5949576581802598016      & 10.61  &  1.29 &     1800  \\
    \noalign{\smallskip}
    \noalign{\smallskip}
    \multicolumn{5}{l}{IC\,4725$^{3n}$}	\\
    \noalign{\smallskip}
150    &      4093279759336089856         & 6.74  &  1.83 &     90 \\
251    &      4093283264029578624        & 6.46  &  1.64 &     60  \\
    \noalign{\smallskip}
    \noalign{\smallskip}
    \multicolumn{5}{l}{NGC\,3680$^{4n}$}	\\
    \noalign{\smallskip}
13    &      5382930242052786688        & 10.48  &  1.32 &     1800  \\
26    &    5382178657135395456     & 10.62  &  1.29 &     1800 \\
34    &     5382185318628228352        & 10.37  &  1.08 &      1800  \\
41    &      5382186662956114304       & 10.60  &  1.29 &      1800  \\
44    &      5382185151122208768      & 9.65  &  1.37 &      900 \\
53    &     5382182230549912448         & 10.55  &  1.29 &      1800  \\
    \noalign{\smallskip}
    \noalign{\smallskip}
    \multicolumn{5}{l}{NGC\,3960$^{5n}$}	\\
    \noalign{\smallskip}
44    &     5343948878369538560         & 12.20  &  1.52 &     3600  \\
102    &     5343854973208381312         & 10.96  &  1.71 &     3600  \\
    \hline

\hline
\end{tabular}
\end{minipage}%
\hspace{1cm}
\begin{minipage}[t]{0.40\textwidth}
\vspace{0pt}
\raggedright
\normalsize
\addtolength{\tabcolsep}{-3pt}
\begin{tabular}{p{0.7cm}cccc}
\hline
\hline
ID & Gaia DR3 & $G$ & $G_{\rm BP-RP}$ & Exp.time\\
   &          & mag & mag & s\\
\hline
\hline

    \noalign{\smallskip}
    \multicolumn{5}{l}{NGC\,5822$^{6n}$}	\\
    \noalign{\smallskip}
1    &       5887670572485812608        & 8.66  &  1.45 &     300  \\
6    &       5887669507333898880        & 10.49  &  1.22 &     1800 \\
8    &       5887667033432920192        & 10.09  &  1.24 &     1800  \\
102    &     5887670705571768064         & 10.54  &  1.22 &     1800  \\
201    &     5887718538677146752         & 9.96  &  1.19 &     900  \\
224    &      5887646451945778176         & 10.50  &  1.23 &     1800 \\
240    &      5887641435423836544         & 9.04  &  1.51 &     600  \\
316    &       5887629100276804352        & 10.16  &  1.25 &     1800  \\
348    &      5887691806775861248        & 10.57  &  1.23 &      1800 \\
375    &       5887695517658166912        & 9.31  &  1.39 &      1200  \\
443    &        5887699640826811520       & 9.35  &  1.39 &     1200  \\
    \noalign{\smallskip}
    \noalign{\smallskip}
    \multicolumn{5}{l}{NGC\,6067$^{7n}$}	\\
    \noalign{\smallskip}
247    &       5932570985323966976        & 9.58  &  1.69 &     900  \\
292    &      5932571432000850688         & 9.56  &  1.70 &     900  \\
303    &      5932571947396952192        & 9.50  &  1.63 &     900  \\
323    &     5932559028137580288      & 9.75  &  1.67 &     900  \\
329    &      5932557035267661440         & 9.32  &  1.73 &     900  	\\
    \noalign{\smallskip}
    \noalign{\smallskip}
    \multicolumn{5}{l}{NGC\,6259$^{8n}$}	\\
    \noalign{\smallskip}
1013    &     5963715678535627648          & 11.74  &  2.01 &     3600   \\
3001    &    5963714617722172544           & 11.42  &  2.04 &      3600  \\
4024    &       5963715094420088960       & 11.46  &  2.01 &      3600  \\
    \noalign{\smallskip}
    \noalign{\smallskip}
    \multicolumn{5}{l}{NGC\,6281$^{9n}$ }	\\
    \noalign{\smallskip}
3    &      5976333437787480448         & 7.65  &  1.29 &     120  \\
4    &      5976330517209580288         & 7.80  &  1.34 &     300  \\
    \noalign{\smallskip}
    \noalign{\smallskip}
    \multicolumn{5}{l}{NGC\,6709$^{10n}$ }	\\
    \noalign{\smallskip}
303    &       4311553948645437568        & 8.58  &  1.52 &    600  \\
    \hline

\hline
\end{tabular}
\end{minipage}

\tablebib{
Star numbering:
(1n)~\citet{Vasilevskis57};
(2n)~\citet{Meibom2000};
(3n)~\citet{Johnson60};
(4n)~\citet{Eggen69};
(5n)~\citet{Janes81};
(6n)~\citet{Bozkurt74};
(7n)~\citet{Thackeray62};
(8n)~\citet{Hawarden74};
(9n)~\citet{Feinstein74};
(10n)~\citet{Hakkila83}.
}
\end{table*}


\begin{table*}
	\centering
    \caption{Main atmospheric parameters of the sample stars.}
    \label{atmosph_param}
    \begin{tabular}{llccrcc}
    \hline
    \hline
    \noalign{\smallskip}

Star ID	&	$T_\text{eff}$~(K)	&	log\,$g$	&	$v_\text{t}$~(km\,s$^{-1}$)	& 	[Fe/H]	&	$\text{n}_{\text{Fe}\,\textsc{i}}$	&	$\text{n}_{\text{Fe}\,\textsc{ii}}$	\\
	\hline
	\noalign{\smallskip}
    \noalign{\smallskip}											%
IC\,4651\,6333  &  	$4484\pm{58}$   &	$2.52\pm{0.15}$   &	$1.46\pm{0.19}$   &	$-0.01\pm{0.09}$   &	$68$   &	$7$   \\
IC\,4651\,7646  &  	$4854\pm{36}$   &	$2.68\pm{0.16}$   &	$1.35\pm{0.15}$   &	$0.04\pm{0.08}$   &	$82$   &	$7$   \\
IC\,4651\,8540  &  	$4738\pm{53}$   &	$2.65\pm{0.18}$   &	$1.28\pm{0.19}$   &	$0.07\pm{0.10}$   &	$80$   &	$7$   \\
IC\,4651\,9025  &  	$4762\pm{47}$   &	$2.71\pm{0.17}$   &	$1.30\pm{0.17}$   &	$0.05\pm{0.09}$   &	$80$   &	$7$   \\
IC\,4651\,9122  &  	$4622\pm{56}$   &	$2.69\pm{0.18}$   &	$1.28\pm{0.20}$   &	$0.05\pm{0.10}$   &	$80$   &	$7$   \\
IC\,4651\,9791  &  	$4440\pm{65}$   &	$2.33\pm{0.18}$   &	$1.40\pm{0.22}$   &	$-0.04\pm{0.11}$   &	$77$   &	$7$   \\
IC\,4651\,4527  &  $4833\pm{42}$   &	$2.81\pm{0.18}$   &	$1.32\pm{0.19}$   &	$0.07\pm{0.09}$   &	$82$   &	$7$   \\

    \noalign{\smallskip}
IC\,4725\,150  &  	$4476\pm{106}$   &	$1.56\pm{0.22}$   &	$2.24\pm{0.31}$    &	$-0.15\pm{0.12}$   &	$53$   &	$7$   \\
IC\,4725\,251  &  	$5235\pm{51}$   &	$1.40\pm{0.35}$   &	$3.40\pm{0.40}$   &	$-0.08\pm{0.10}$   &	$65$   &	$5$   \\

    \noalign{\smallskip}
NGC\,3680\,13  &  	$4616\pm{45}$   &	$2.57\pm{0.15}$   &	$1.21\pm{0.16}$      &	$-0.05\pm{0.08}$   &	$80$   &	$7$   \\
NGC\,3680\,26  &  	$4655\pm{52}$   &	$2.74\pm{0.18}$   &	$1.12\pm{0.22}$      &	$0.03\pm{0.10}$   &	$81$   &	$7$   \\
NGC\,3680\,34  &  	$5016\pm{51}$   &	$3.19\pm{0.22}$   &	$1.02\pm{0.27}$      &	$-0.16\pm{0.11}$   &	$73$   &	$7$   \\
NGC\,3680\,41  &  	$4685\pm{42}$   &	$2.75\pm{0.15}$   &	$1.26\pm{0.18}$      &	$-0.05\pm{0.08}$   &	$81$   &	$7$   \\
NGC\,3680\,44  &  	$4456\pm{60}$   &	$2.28\pm{0.17}$   &	$1.40\pm{0.19}$      &	$-0.07\pm{0.10}$   &	$78$   &	$7$   \\
NGC\,3680\,53  &  	$4642\pm{47}$   &	$2.70\pm{0.15}$   &	$1.23\pm{0.16}$      &	$-0.01\pm{0.09}$   &	$80$   &	$7$   \\
    \noalign{\smallskip}
NGC\,3960\,44  &  	$4711\pm{48}$   &	$2.55\pm{0.19}$   &	$1.11\pm{0.19}$     &	$-0.12\pm{0.10}$   &	$74$   &	$7$   \\
NGC\,3960\,102  &  	$4491\pm{77}$   &	$2.08\pm{0.21}$   &	$1.66\pm{0.23}$    &	$-0.11\pm{0.12}$   &	$73$   &	$7$   \\
    \noalign{\smallskip}
NGC\,5822\,1  &  	$4450\pm{72}$   &	$2.07\pm{0.2}$   &	$1.55\pm{0.22}$     &	$-0.17\pm{0.12}$   &	$75$   &	$7$   \\
NGC\,5822\,6  &  	$5154\pm{29}$   &	$3.07\pm{0.16}$   &	$1.18\pm{0.14}$     &	$-0.03\pm{0.07}$   &	$86$   &	$7$   \\
NGC\,5822\,8  &  	$5050\pm{28}$   &	$2.91\pm{0.15}$   &	$1.24\pm{0.12}$     &	$0.03\pm{0.07}$   &	$85$   &	$7$   \\
NGC\,5822\,102  &  	$5141\pm{29}$   &	$3.11\pm{0.16}$   &	$1.23\pm{0.13}$    &	$-0.05\pm{0.07}$   &	$85$   &	$7$   \\
NGC\,5822\,201  &  	$5261\pm{37}$   &	$3.03\pm{0.21}$   &	$1.41\pm{0.17}$    &	$0.00\pm{0.10}$   &	$84$   &	$7$   \\
NGC\,5822\,224  &  	$5121\pm{27}$   &	$2.90\pm{0.15}$   &	$1.19\pm{0.13}$    &	$-0.01\pm{0.07}$   &	$86$   &	$7$   \\
NGC\,5822\,240  &  	$4413\pm{72}$   &	$2.09\pm{0.19}$   &	$1.49\pm{0.22}$    &	$-0.12\pm{0.11}$   &	$74$   &	$7$   \\
NGC\,5822\,316  &  	$5094\pm{29}$   &	$3.00\pm{0.16}$   &	$1.28\pm{0.13}$    &	$0.05\pm{0.07}$   &	$85$   &	$7$   \\
NGC\,5822\,348  &  	$5118\pm{31}$   &	$3.15\pm{0.17}$   &	$1.11\pm{0.14}$    &	$0.06\pm{0.08}$   &	$86$   &	$7$   \\
NGC\,5822\,375  &  	$4665\pm{50}$   &	$2.49\pm{0.17}$   &	$1.49\pm{0.18}$    &	$-0.06\pm{0.09}$   &	$79$   &	$7$   \\
NGC\,5822\,443  &  	$4733\pm{42}$   &	$2.70\pm{0.13}$   &	$1.54\pm{0.14}$    &	$-0.06\pm{0.07}$   &	$70$   &	$7$   \\

    \noalign{\smallskip}
NGC\,6067\,247  &  	$4578\pm{99}$   &	$1.85\pm{0.2}$   &	$2.16\pm{0.29}$    &	$-0.11\pm{0.11}$   &	$44$   &	$4$   \\
NGC\,6067\,292  &  	$4458\pm{108}$   &	$1.85\pm{0.22}$   &	$2.15\pm{0.34}$    &	$-0.06\pm{0.13}$   &	$58$   &	$4$   \\
NGC\,6067\,303  &  	$4473\pm{101}$   &	$1.64\pm{0.20}$   &	$2.70\pm{0.39}$      &	 $-0.36\pm{0.11}$   &	$40$   &	$4$   \\
NGC\,6067\,323  &  	$4702\pm{76}$   &	$1.61\pm{0.23}$   &	$2.40\pm{0.34}$     &	$-0.17\pm{0.12}$   &	$59$   &	$6$   \\
NGC\,6067\,329  &  	$4299\pm{98}$   &	$1.74\pm{0.19}$   &	$2.35\pm{0.34}$     &	$-0.23\pm{0.11}$   &	$52$   &	$5$   \\

    \noalign{\smallskip}													
NGC\,6259\,1013  &  	$4529\pm{73}$   &	$1.98\pm{0.16}$   &	$1.78\pm{0.22}$   &	$-0.03\pm{0.09}$   &	$56$   &	$7$   \\
NGC\,6259\,3001  &  	$4474\pm{106}$   &	$1.97\pm{0.21}$   &	$1.83\pm{0.30}$    &	$-0.03\pm{0.12}$   &	$50$   &	$7$   \\
NGC\,6259\,4024  &  	$4507\pm{92}$   &	$1.95\pm{0.19}$   &	$1.83\pm{0.27}$   &	$-0.06\pm{0.11}$   &	$48$   &	$7$   \\
    \noalign{\smallskip}
NGC\,6281\,3  &  	$4976\pm{37}$   &	$2.48\pm{0.17}$   &	$1.65\pm{0.15}$    &	$-0.03\pm{0.08}$   &	$80$   &	$7$   \\
NGC\,6281\,4  &  	$5006\pm{41}$   &	$2.46\pm{0.19}$   &	$1.74\pm{0.17}$    &	$-0.04\pm{0.09}$   &	$77$   &	$7$   \\
    \noalign{\smallskip}
NGC\,6709\,303  &  	$4727\pm{70}$   &	$1.96\pm{0.25}$   &	$1.99\pm{0.26}$    &	$-0.24\pm{0.13}$   &	$69$   &	$7$   \\

   \noalign{\smallskip}
NGC\,6940\,28  &  	$5087\pm{31}$   &	$3.14\pm{0.16}$   &	$1.14\pm{0.15}$   &	$0.08\pm{0.08}$   &	$85$   &	$7$   \\
NGC\,6940\,30  &  	$4901\pm{37}$   &	$2.76\pm{0.17}$   &	$1.32\pm{0.16}$   &	$0.03\pm{0.08}$   &	$82$   &	$7$   \\
NGC\,6940\,67  &  	$5053\pm{42}$   &	$3.10\pm{0.19}$   &	$1.26\pm{0.17}$   &	$0.13\pm{0.10}$   &	$84$   &	$7$   \\
NGC\,6940\,87  &  	$5072\pm{37}$   &	$3.13\pm{0.19}$   &	$1.21\pm{0.16}$   & $0.10\pm{0.09}$   &	$85$   &	$7$   \\
NGC\,6940\,101  &  	$5081\pm{39}$   &	$3.19\pm{0.19}$   &	$1.23\pm{0.18}$   &	$0.12\pm{0.09}$   &	$85$   &	$7$   \\
NGC\,6940\,105  &  	$4753\pm{46}$   &	$2.62\pm{0.18}$   &	$1.29\pm{0.18}$   &	$0.04\pm{0.09}$   &	$81$   &	$7$   \\
NGC\,6940\,108  &  	$5230\pm{42}$   &	$3.20\pm{0.23}$   &	$1.31\pm{0.19}$   &	$0.02\pm{0.10}$   &	$84$   &	$7$   \\
NGC\,6940\,132  &  	$4984\pm{38}$   &	$2.98\pm{0.17}$   &	$1.28\pm{0.17}$   &	$0.13\pm{0.09}$   &	$83$   &	$7$   \\
NGC\,6940\,138  &  	$5057\pm{33}$   &	$3.08\pm{0.16}$   &	$1.18\pm{0.15}$   &	$0.04\pm{0.08}$   &	$84$   &	$7$   \\
NGC\,6940\,139  &  	$5051\pm{36}$   &	$3.07\pm{0.18}$   &	$1.24\pm{0.16}$   &	$0.07\pm{0.09}$   &	$84$   &	$7$   \\
NGC\,6940\,152  &  	$4954\pm{36}$   &	$2.89\pm{0.16}$   &	$1.33\pm{0.16}$   &	$0.10\pm{0.08}$   &	$82$   &	$7$   \\       
    \hline
    \end{tabular}
\end{table*}

\begin{table*}
	\centering
    \caption{Elemental abundances of the sample stars.}
    \label{element-abund}
    \begin{tabular}{lcccccc}
    \hline
    \hline
    \noalign{\smallskip}
Star ID	&	[C/Fe]	&	[N/Fe]	&	[O/Fe]	& 	$^{12}\mathrm{C}/^{13}\mathrm{C}$	&	$A$(Li)$_{\mathrm{NLTE}}$	&	Evol. Stage	\\
	\hline
	\noalign{\smallskip}
    \noalign{\smallskip}
IC\,4651\,6333	&	$-0.06\pm{0.01}(2)$	&	$0.41\pm{0.04}(10)$	&	$0.22\pm{0.02}$	&	$24\pm{2}$	&	$1.38\pm{0.02}$	&	BB	\\
IC\,4651\,7646	&	$-0.28\pm{0.01}(1)$	&	$0.3\pm{0.04}(10)$	&	$0.06\pm{0.03}$	&	$17\pm{2}$	&	$0.15\pm{0.85}$	&	RC	\\
IC\,4651\,8540	&	$-0.18\pm{0.01}(1)$	&	$0.17\pm{0.06}(8)$	&	$0.05\pm{0.03}$	&	—	&	$0.93\pm{0.08}$	&	BB	\\
IC\,4651\,9025	&	$-0.19\pm{0.01}(2)$	&	$0.23\pm{0.05}(8)$	&	$0.04\pm{0.04}$	&	$15\pm{2}$	&	$0.82\pm{0.11}$	&	RC	\\
IC\,4651\,9122	&	$-0.2\pm{0.01}(1)$	&	$0.25\pm{0.05}(10)$	&	$0.06\pm{0.02}$	&	$26\pm{2}$	&	$-0.1^{(*)}$	&	BB	\\
IC\,4651\,9791	&	$-0.14\pm{0.01}(1)$	&	$0.34\pm{0.05}(9)$	&	$0.13\pm{0.02}$	&	$28\pm{5}$	&	$1.34\pm{0.02}$	&	BB	\\
IC\,4651\,14527	&	$-0.09\pm{0.03}(2)$	&	$0.28\pm{0.05}(10)$	&	$0.1\pm{0.03}$	&	$28\pm{5}$	&	$0.16^{(*)}$	&	BB	\\
\noalign{\smallskip}
IC\,4725\,150	&	$-0.11\pm{0.01}(1)$	&	$0.56\pm{0.07}(9)$	&	$0.18\pm{0.02}$	&	$25\pm{4}$	&	$0.67^{(*)}$	&	RGB	\\
IC\,4725\,251	&	$-0.24\pm{0.01}(2)$	&	$0.5\pm{0.02}(7)$	&	$0\pm{0.02}$	&	—	&	$1.33^{(*)}$	&	RGB	\\
\noalign{\smallskip}
NGC\,3680\,13	&	$-0.15\pm{0.01}(1)$	&	$0.2\pm{0.03}(9)$	&	$0.15\pm{0.02}$	&	—	&	$1.41\pm{0.02}$	&	BB	\\
NGC\,3680\,26	&	$-0.21\pm{0.01}(1)$	&	$0.18\pm{0.08}(8)$	&	$0.16\pm{0.03}$	&	—	&	$1.4\pm{0.02}$	&	BB	\\
NGC\,3680\,34	&	$-0.14\pm{0.02}(2)$	&	$0.38\pm{0.03}(9)$	&	$0.29\pm{0.03}$	&	—	&	$0.84^{(*)}$	&	BB	\\
NGC\,3680\,41	&	$-0.18\pm{0.01}(1)$	&	$0.22\pm{0.04}(8)$	&	$0.15\pm{0.02}$	&	—	&	$0.97\pm{0.04}$	&	BB	\\
NGC\,3680\,44	&	$-0.16\pm{0.01}(1)$	&	$0.3\pm{0.05}(10)$	&	$0.22\pm{0.02}$	&	—	&	$0.04^{(*)}$	&	BB	\\
NGC\,3680\,53	&	$-0.16\pm{0.02}(2)$	&	$0.19\pm{0.04}(9)$	&	$0.15\pm{0.03}$	&	—	&	$1.41\pm{0.02}$	&	BB	\\
\noalign{\smallskip}
NGC\,3960\,44	&	$-0.24\pm{0.01}(2)$	&	$0.22\pm{0.06}(10)$	&	$-0.05\pm{0.07}$$^{({\dagger})}$	&	—	&	$0.97\pm{0.06}$	&	BB 	\\
NGC\,3960\,102	&	$-0.26\pm{0.01}(1)$	&	$0.39\pm{0.04}(9)$	&	$-0.06\pm{0.07}$$^{({\dagger})}$	&	—	&	$0.05^{(*)}$	&	AB	\\
\noalign{\smallskip}
NGC\,5822\,1	&	$-0.13\pm{0.01}(1)$	&	$0.49\pm{0.03}(9)$	&	$0.23\pm{0.02}$	&	$22\pm{5}$	&	$0.14^{(*)}$	&	AB	\\
NGC\,5822\,6	&	$-0.19\pm{0.03}(2)$	&	$0.31\pm{0.03}(7)$	&	$0.07\pm{0.06}$	&	—	&	$1.51\pm{0.05}$	&	BB	\\
NGC\,5822\,8	&	$-0.29\pm{0.02}(2)$	&	$0.26\pm{0.04}(10)$	&	$-0.05\pm{0.03}$	&	—	&	$0.81\pm{0.14}$	&	RC	\\
NGC\,5822\,102	&	$-0.29\pm{0.01}(1)$	&	$0.12\pm{0.06}(8)$	&	$0.13\pm{0.05}$	&	—	&	$1.56\pm{0.04}$	&	BB 	\\
NGC\,5822\,201$^{(**)}$	&	$0.12\pm{0.03}(2)$	&	$0.33\pm{0.05}(10)$	&	$0.08\pm{0.05}$	&	27$^{(*)}$	&	$1.07\pm{0.15}$	&	RC	\\
NGC\,5822\,224	&	$-0.21\pm{0.01}(2)$	&	$0.3\pm{0.03}(7)$	&	$-0.03\pm{0.04}$	&	—	&	—	&	BB	\\
NGC\,5822\,240	&	$-0.21\pm{0.01}(1)$	&	$0.41\pm{0.04}(9)$	&	$0.14\pm{0.02}$	&	—	&	$1.44\pm{0.01}$	&	AB	\\
NGC\,5822\,316	&	$-0.28\pm{0.01}(2)$	&	$0.3\pm{0.04}(8)$	&	$0.08\pm{0.02}$	&	—	&	$1\pm{0.08}$	&	RC	\\
NGC\,5822\,348	&	$-0.21\pm{0.01}(1)$	&	$0.23\pm{0.03}(8)$	&	$0.12\pm{0.04}$	&	—	&	$0.7\pm{0.29}$	&	BB	\\
NGC\,5822\,375	&	$-0.16\pm{0.01}(1)$	&	$0.35\pm{0.02}(9)$	&	$0.17\pm{0.03}$	&	$22\pm{2}$	&	$0.49\pm{0.16}$	&	BB	\\
NGC\,5822\,443	&	$-0.13\pm{0.03}(2)$	&	$0.4\pm{0.04}(10)$	&	$0.22\pm{0.03}$	&	$22\pm{5}$	&	$0.42^{(*)}$	&	BB	\\
\noalign{\smallskip}
NGC\,6067\,247	&	$-0.11\pm{0.01}(1)$	&	$0.63\pm{0.07}(8)$	&	$0.16\pm{0.02}$	&	$25\pm{2}$	&	$1.4\pm{0.02}$	&	RGB	\\
NGC\,6067\,292	&	$-0.06\pm{0.01}(1)$	&	$0.7\pm{0.07}(10)$	&	$0.23\pm{0.03}$	&	$27\pm{5}$	&	$0.57^{(*)}$	&	RGB	\\
NGC\,6067\,303	&	$0.02\pm{0.01}(1)$	&	$0.61\pm{0.03}(4)$	&	$0.26\pm{0.03}$	&	$22\pm{5}$	&	—	&	RGB	\\
NGC\,6067\,323	&	$-0.17\pm{0.01}(1)$	&	$0.48\pm{0.02}(9)$	&	$0.1\pm{0.02}$	&	$28\pm{5}$	&	$1.26\pm{0.04}$	&	RGB	\\
NGC\,6067\,329	&	$0.03\pm{0.01}(2)$	&	$0.73\pm{0.06}(10)$	&	$0.28\pm{0.02}$	&	$24\pm{5}$	&	$0.92\pm{0.04}$	&	RGB	\\
\noalign{\smallskip}
NGC\,6259\,1013	&	$-0.09\pm{0.01}(2)$	&	$0.49\pm{0.06}(10)$	&	$0.11\pm{0.03}$	&	$29\pm{5}$	&	$1.55\pm{0.02}$	&	RGB	\\
NGC\,6259\,3001	&	$-0.06\pm{0.01}(2)$	&	$0.52\pm{0.07}(10)$	&	$0.12\pm{0.03}$	&	$31\pm{5}$	&	$1.19\pm{0.03}$	&	RGB	\\
NGC\,6259\,4024	&	$-0.07\pm{0.01}(2)$	&	$0.57\pm{0.05}(10)$	&	$0.17\pm{0.03}$	&	$20\pm{5}$	&	$1.46\pm{0.03}$	&	RGB	\\
\noalign{\smallskip}
NGC\,6281\,3	&	$-0.19\pm{0.01}(1)$	&	$0.4\pm{0.06}(10)$	&	$0.12\pm{0.03}$	&	$23\pm{5}$	&	$1.23\pm{0.07}$	&	BB 	\\
NGC\,6281\,4	&	$-0.22\pm{0.02}(2)$	&	$0.36\pm{0.06}(10)$	&	$0.14\pm{0.03}$	&	$22\pm{5}$	&	—	&	BB 	\\
\noalign{\smallskip}
NGC\,6709\,303	&	$-0.17\pm{0.01}(1)$	&	$0.42\pm{0.03}(9)$	&	$0.14\pm{0.02}$	&	$26\pm{5}$	&	$1.2\pm{0.04}$	&	BB	\\
\noalign{\smallskip}
NGC\,6940\,28	&	$-0.22\pm{0.01}(2)$	&	$0.29\pm{0.1}(8)$	&	$0.05\pm{0.05}$	&	$20\pm{4}$	&	$1.4\pm{0.06}$	&	BB	\\
NGC\,6940\,30	&	$-0.22\pm{0.01}(1)$	&	$0.35\pm{0.04}(8)$	&	$0.14\pm{0.05}$	&	$16\pm{5}$	&	$0.74\pm{0.24}$	&	RC	\\
NGC\,6940\,67	&	$-0.24\pm{0.01}(1)$	&	$0.32\pm{0.04}(9)$	&	$0.07\pm{0.07}$	&	—	&	$1.17\pm{0.14}$	&	BB	\\
NGC\,6940\,87	&	$-0.25\pm{0.03}(2)$	&	$0.27\pm{0.07}(8)$	&	$0.06\pm{0.07}$	&	—	&	$1.19\pm{0.13}$	&	BB	\\
NGC\,6940\,101	&	$-0.32\pm{0.01}(1)$	&	$0.32\pm{0.04}(6)$	&	$-0.02\pm{0.07}$	&	$18\pm{5}$	&	$0.76\pm{0.31}$	&	RC	\\
NGC\,6940\,105	&	$-0.23\pm{0.01}(1)$	&	$0.25\pm{0.04}(9)$	&	$0.04\pm{0.04}$	&	—	&	$0.38\pm{0.28}$	&	BB	\\
NGC\,6940\,108	&	$-0.12\pm{0.01}(1)$	&	$0.36\pm{0.1}(7)$	&	$0.11\pm{0.12}$	&	—	&	$1.07\pm{0.34}$	&	BB	\\
NGC\,6940\,132	&	$-0.23\pm{0.01}(1)$	&	$0.3\pm{0.06}(10)$	&	$0.05\pm{0.04}$	&	$25\pm{5}$	&	$0.68\pm{0.23}$	&	BB	\\
NGC\,6940\,138	&	$-0.19\pm{0.01}(1)$	&	$0.37\pm{0.09}(9)$	&	$0.05\pm{0.05}$	&	—	&	$1.35\pm{0.06}$	&	BB	\\
NGC\,6940\,139	&	$-0.23\pm{0.02}(2)$	&	$0.36\pm{0.06}(8)$	&	$0.04\pm{0.07}$	&	$13\pm{5}$	&	$1.14\pm{0.11}$	&	RC	\\
NGC\,6940\,152	&	$-0.44\pm{0.01}(1)$	&	$0.42\pm{0.08}(10)$	&	$0.04\pm{0.04}$	&	$6\pm{2}$	&	$0.14^{(*)}$	&	RC	\\ 
    \hline
    \end{tabular}
    \tablefoot{$^{(*)}$ marks the upper limit value of $A$(Li)$_{\mathrm{NLTE}}$ and the lowest value of $^{12}\mathrm{C}/^{13}\mathrm{C}$. $^{(**)}$ marks the barium star. $^{({\dagger})}$ marks [O/Fe] values in the NGC\,3960 stars, for which we adopted the mean value of [O/H]~=~$-0.17$ determined for this cluster in \citet{Tautvaisiene16}.} 
\end{table*}

\begin{table*}
	\raggedright
    \caption{Lithium abundances determined for stars of the previous studies.}
    \label{li-previous-studies}
    \begin{tabular}{lcc}
    \hline
    \hline
    \noalign{\smallskip}
Star ID	&	$A$(Li)$_{\mathrm{NLTE}}$	&	Evol. Stage	\\
	\hline
	\noalign{\smallskip}
    \noalign{\smallskip}										%
IC\,4756\,12	&	$0.4^{(*)}$	&	RC	\\
IC\,4756\,38	&	$0.84\pm{0.24}$	&	RC	\\
IC\,4756\,42	&	$0.69^{(*)}$	&	RC	\\
IC\,4756\,101	&	$0.69^{(*)}$	&	RC	\\
IC\,4756\,109	&	$0.42^{(*)}$	&	RC	\\
IC\,4756\,164	&	$0.12^{(*)}$	&	RC	\\
\noalign{\smallskip}
NGC\,5316\,31	&	$1.3\pm{0.03}$	&	RC	\\
NGC\,5316\,35	&	$1.17\pm{0.02}$	&	RC	\\
NGC\,5316\,45	&	$1.08\pm{0.02}$	&	RC	\\
NGC\,5316\,72	&	$1.5\pm{0.01}$	&	RC	\\
    \hline
    \end{tabular}
    \tablefoot{$^{(*)}$ marks the upper limit value of lithium abundance}
\end{table*}

\end{document}